\documentclass{article}
\usepackage[letterpaper,margin=1in]{geometry}
\usepackage{times}
\usepackage[round,authoryear]{natbib}
\usepackage{xcolor}
\definecolor{ink}{RGB}{19,68,95}
\newcounter{algorithm}
\usepackage{amsmath,amssymb,amsthm,mathtools,booktabs,multirow,graphicx,microtype,url,hyperref}

\hypersetup{pdftitle={Preserve the Target, Relax the Sharpness: Certified Compression for Scalable Instrumental Variable Partial Identification},pdfauthor={Irmaan Mirzanejad},colorlinks=true,allcolors=ink}
\newtheorem{theorem}{Theorem}
\newtheorem{proposition}[theorem]{Proposition}
\newtheorem{corollary}[theorem]{Corollary}
\newcommand{\E}{\mathbb E}
\newcommand{\R}{\mathbb R}
\newcommand{\Id}{\mathcal I}

\newcommand{\width}{\operatorname{width}}
\title{\bfseries\color{ink}Preserve the Target, Relax the Sharpness\\[5pt]
\large Certified Compression for Scalable Instrumental Variable Partial Identification}
\author{Irmaan Mirzanejad\\[3pt]\small GREYC, Universit\'e de Caen Normandie, CNRS, France}
\date{}
\begin{document}
\maketitle

\begin{abstract}
Computing sharp causal bounds can be expensive when an outcome takes many values. We ask when a smaller instrumental-variable model suffices to certify a decision about the original effect. Using classical barycentric randomization, we map every feasible latent law to a smaller law with the corresponding observed probabilities, the same treatment responses and the same designated causal mean. The compressed bounds can widen. Even arbitrarily small local changes to outcomes can turn a point-identified effect into an interval of unit width. Nested refinement lets an analyst stop as soon as the bounds settle a threshold question. The construction also preserves selected cross-world moments and transports simultaneous confidence regions on a fixed outcome grid. In a synthetic benchmark with 512 outcome values, retaining 32 gave a median paired speedup of $236\times$ relative to the fastest successful exact backend tested per run. In a separate threshold experiment, the median speedup was $3.20\times$ for mass-weighted refinement against exact methods allowed to stop early. We report where compression remains inconclusive and illustrate the cost of conservative bounds on job-training data.
\end{abstract}

\section{When can a smaller model settle a causal question?}
\label{sec:intro}
Partial identification reports the set of causal effects compatible with the observed data and maintained assumptions when the data do not justify a unique causal effect \citep{manski1990,manski2003}. An identified set is \emph{sharp} when it contains exactly all such compatible target values, rather than merely a valid outer set; this avoids replacing genuine causal ambiguity by an unjustified point estimate. Instrumental-variable (IV) models with imperfect compliance are a canonical example \citep{imbensangrist1994,balkepearl1997}. Yet the representation required to preserve \emph{sharpness} can itself become the bottleneck when outcomes have many ordered support points, as happens after fine discretization of continuous measurements, with rich ordinal outcomes, or when the same causal model must be queried repeatedly at multiple resolutions. There are two distinct computational obstacles. Pointwise sharp bounds can require large latent-response linear programs (LPs). Separately, exact \emph{analytical} sharp bounds may have unavoidable output-size growth. For a binary instrument $Z$, binary treatment $D$, and outcome support of size $n$, Boushehrian et al. show that the exact sharp average treatment effect (ATE) formula contains
\begin{equation}
N(n)=5\,4^{n-1}-2^{n+2}+4
\label{eq:termcount}
\end{equation}
linear pieces and establish exponential lower bounds for exact analytical representations \citep{boushehrian2026}. This does not say that every pointwise LP takes exponential time. It says that an exact sharp symbolic representation cannot generally be made small. The natural computational response is to work with fewer
outcome values. However, replacing numerical outcomes by
representative values can change their means and therefore
change the average treatment effect (ATE) being studied.
It can also alter which causal effects remain compatible
with the observed data.

Our approach separates three questions. First, \emph{ does the
reduced representation preserve the causal quantity of
interest?} Second, \emph{does it retain every causal effect
compatible with the original data and assumptions?}
Third, \emph{how much precision is lost by using fewer outcome
values?}

We preserve the causal quantity and compatibility
guarantees exactly, while allowing the resulting bounds
to be wider. The idea begins with a simple probability construction.
An outcome value of $0.4$, for example, can be represented
by a $0.6$ probability of outcome $0$ and a $0.4$
probability of outcome $1$. Its expected value remains
$0.4$. We apply such representations to the potential
outcomes underlying the IV model and prove that every
original compatible causal model has a corresponding
compressed model with the same treatment effect. This gives the central guarantee of the paper:
\emph{every causal effect compatible with the original
	IV model remains compatible after compression.}
The smaller problem can therefore provide valid bounds
for the original scientific question. The key distinction from numerical interpolation is
the preservation of compatibility across latent causal
models, established formally in Theorem~\ref{th:finiteiv}.
Section~\ref{sec:related} positions this guarantee
relative to quantization and causal abstraction.

\paragraph{Contributions.}
We make two main contributions. \emph{(1) Certified causal compression:} We construct a mean-preserving stochastic representation of finite-IV models that preserves the original causal target and treatment-response restrictions, while guaranteeing that the compressed identified interval contains the original sharp interval (Theorem~1). We characterize the preservation requirements,
sharpness limits, and anytime decision certification
(Theorems~3,~5 and Propositions~6--7).
The same representation also preserves a restricted
class of nonlinear causal targets and polynomial
moment restrictions
(Appendix~\ref{app:nonlinear-moments}). \emph{(2) Finite-sample inference:} We establish nonasymptotic coverage guarantees under compression (Theorem~8) and extend them to simultaneous confidence regions, including those based on the Dvoretzky--Kiefer--Wolfowitz (DKW) inequality (Appendix~\ref{app:confidence-pushforward}). We validate the framework through theoretical checks, computational benchmarks, decision-certification experiments, and finite-sample evaluations.

\paragraph{When can computation stop?}
Many causal questions require a reliable conclusion rather
than exact numerical bounds. For example, if a certified
compressed ATE interval lies entirely above zero, every
effect compatible with the original IV model must be
positive. This enables early stopping as soon as the
desired causal conclusion is established, without solving
the original sharp-bound problem. When the interval
remains inconclusive, nested refinement progressively
improves its precision while preserving validity.

\section{Related work}
\label{sec:related}
\paragraph{Partial identification and IV bounds.}
Manski developed the general partial-identification perspective \citep{manski1990,manski2003}; Balke--Pearl derived sharp nonparametric bounds under imperfect compliance and Bonet studied IV geometry \citep{balkepearl1997,bonet2001}. Tight symbolic and automated optimization methods now cover broad discrete causal models \citep{sachs2023,duarte2024}. In particular, Duarte et al. use certified global optimization to progressively tighten valid outer bounds while keeping the original causal representation fixed. Our representation-level certificate is complementary: compression can precede such an optimizer, because an outer bound on a compressed identified set is automatically an outer bound on the original target set. Proposition~\ref{prop:outercomposition}
formalizes this composition and separates
representation refinement from optimizer
refinement. Appendix~\ref{app:autobounds}
clarifies the AutoBounds comparison boundary:
our reported nonlinear benchmarks use
independently constructed SCIP and HiGHS
formulations, not the AutoBounds front-end. Song et al. study categorical IV characterization and inference \citep{song2024}. Chernozhukov et al. and Rosen develop general confidence-set machinery for partially identified models and moment inequalities \citep{chernozhukov2007,rosen2008}. These methods address identification or inference for a specified representation. Our question is orthogonal: when the representation itself is large, which reduction operations preserve the target and a valid outer set by construction?

Joint potential-outcome functionals and their
identification regions have been studied previously
\citep{fanguerrezhu2017,kitagawa2021};
general polynomial causal optimization is available
\citep{duarte2024}. Our nonlinear extension studies
a different question: which targets and restrictions
remain valid when the underlying causal representation
is compressed. It is a representation-preservation
result that can be combined with established
nonlinear outer-bound optimizers.

\paragraph{Coarsening, discretization, and quantization.}
Coarsening can change causal targets and identified sets. Gabriel et al. study partial identification when a coarsened exposure is itself the target, while Ou--Nabi analyze discretization bias for causal functionals \citep{gabriel2025,ou2026}. Dual quantization uses randomized barycentric splitting with intrinsic stationarity \citep{pageswilbertz2012}. We use that interpolation property as an ingredient, then prove a causal product lift, a target-set certificate, and a necessity result within a shared product-kernel class. The interpolation identity itself is classical. Its role here is to keep every feasible original explanation available after compression. Preserving an observed average alone would give no such guarantee about unobserved potential outcomes.

\paragraph{Causal abstraction.}
Rubenstein et al. formalize exact transformations across structural causal models \citep{rubenstein2017}; Beckers--Halpern refine abstraction notions \citep{beckershalpern2019}; Geiger et al. give a broad causal-abstraction theory for mechanistic interpretability \citep{geiger2025}; Xia--Bareinboim explicitly study inference under lossy projected abstractions \citep{xia2025}; and Buchholz et al. define stochastic transformations between causal spaces \citep{buchholz2024}. The relevant guarantee for partial identification is
one-sided compatibility between causal models.

The key distinction is between preserving numerical
expectations and preserving causal compatibility.
Mean-preserving interpolation maintains the expectation
of each transformed outcome. Our causal lift additionally
preserves the designated effect, observation equations,
and admissible treatment-response patterns for every
original feasible latent model. This establishes
identified-set inclusion and supports certified
optimization using a smaller representation.
The guarantee is target-specific and one-sided:
additional compressed models may widen the bounds,
creating the sharpness--computation tradeoff studied
throughout the paper.
Appendix~\ref{app:rw} summarizes
the closest methodological lineages
and their respective guarantees.

\section{Certified compression for finite IV models}
\label{sec:method}
Let $Z\in\{0,\ldots,K-1\}$ denote the instrument and
$D\in\{0,\ldots,J-1\}$ the treatment. Outcomes take ordered numerical
values
$
g=(g_0<\cdots<g_{n-1}).
$
For each treatment value $d$, let $Y_d$ denote the potential outcome under
treatment $d$; for each instrument value $z$, let $D_z$ denote the treatment
that would be taken under $Z=z$. Under consistency ($Y=Y_D$), exclusion
(the instrument affects the outcome only through treatment), and random
assignment
$
Z\perp(\mathbf Y,\mathbf D),
$
a latent response type is
$
(\mathbf Y,\mathbf D)
=
((Y_0,\ldots,Y_{J-1}),(D_0,\ldots,D_{K-1})).
$
A \emph{response type} describes a complete hypothetical
profile for one unit: the outcome it would have under
each treatment and the treatment it would receive under
each instrument value. The latent distribution $q$
assigns probabilities to these profiles. The set $\mathcal R$ specifies which treatment-response
patterns are permitted by the causal assumptions.
For example, a monotonicity assumption can exclude
particular patterns of treatment switching.
Let $\mathcal R\subseteq\{0,\ldots,J-1\}^K$ denote the allowed class of treatment-response vectors. Write $q_{\mathbf y,\mathbf d}$ for the latent probability of outcome-index
vector
$
\mathbf y=(y_0,\ldots,y_{J-1})
$
and treatment-response vector $\mathbf d\in\mathcal R$. Let
$
p_{ydz}:=\Pr(Y=g_y,D=d\mid Z=z)
$
denote the observed conditional cell probability. Then
\begin{equation}
	p_{ydz}
	=
	\sum_{\mathbf y,\mathbf d'}
	q_{\mathbf y,\mathbf d'}
	\mathbf1\{d'_z=d\}
	\mathbf1\{y_d=y\}.
	\label{eq:finiteobs}
\end{equation}
Equivalently, write
$
Aq=p,
$
where $A$ is the linear response-type observation operator induced by
Eq.~\eqref{eq:finiteobs}. For $\alpha\in\R^J$ and intercept $\gamma$, define the affine mean target
\[
\theta(q)
=
\gamma+\sum_{d=0}^{J-1}\alpha_d\E_q[Y_d],
\]
and its sharp identified set
$
\Id_\theta(p)
=
\{\theta(q):q\text{ is model-feasible and }Aq=p\}.
$
For the binary average treatment effect (ATE),
$J=2$, $\alpha=(-1,1)$, and $\gamma=0$.
\paragraph{Representing outcomes probabilistically.}
We retain $m$ numerical outcome values and represent
each original outcome by probabilities over these
retained values. The matrix $T$ stores those
probabilities: $T_{ay}$ is the probability assigned
to retained outcome $r_a$ when the original outcome
is $g_y$. Because these entries are probabilities, they are
nonnegative and sum to one for each original outcome.
This is the meaning of \emph{column-stochastic}.
Requiring their weighted average to equal $g_y$
makes the representation \emph{mean preserving}.
Let
$
r=(r_0<\cdots<r_{m-1})
$
be the retained outcome support and
$T\in\R^{m\times n}$ a column-stochastic map, meaning
\[
T_{ay}\ge0,
\qquad
\sum_{a=0}^{m-1}T_{ay}=1
\quad\text{for every }y.
\]
We use $m$ for a generic surrogate support cardinality in the theory and
$M$ for the chosen retained-support budget in experiments; in fixed-size
experiments, $m=M$.

The mean-preservation condition
$
r^TT=g^T
$
is equivalent to
\[
\sum_{a=0}^{m-1}r_aT_{ay}=g_y
\quad\text{for every original support point }g_y.
\]
Thus each original outcome value is preserved in expectation.

We next transform the unobserved potential outcomes.
The same outcome map $T$ is applied separately to
each potential-outcome coordinate, while the
treatment-response pattern is kept fixed.
We call this transformation the \emph{product lift}
because its probabilities multiply across the
potential-outcome coordinates:
\begin{equation}
	\bar q_{\mathbf a,\mathbf d}
	=
	\sum_{\mathbf y}
	q_{\mathbf y,\mathbf d}
	\prod_{h=0}^{J-1}T_{a_hy_h}.
	\label{eq:productlift}
\end{equation}
Let $\bar Y_d$ denote the resulting surrogate potential outcome on support
$r$, let $\bar p$ denote the observed law induced by $\bar q$, and let
$\Id_{\theta,m}(\bar p)$ denote the corresponding surrogate identified set.

\begin{theorem}[Finite-IV target-preserving lift]\label{th:finiteiv}
Assume $T\ge0$, $\mathbf1_m^TT=\mathbf1_n^T$, and $r^TT=g^T$, where $\mathbf1_k$ denotes the $k$-dimensional all-ones vector. Then for every finite $J,K$ and every treatment-response class $\mathcal R$: (i) observation commutes, $\bar p_{adz}=\sum_yT_{ay}p_{ydz}$; (ii) the full marginal distribution of $\mathbf D$ is unchanged; (iii) $\E_{\bar q}[\bar Y_d]=\E_q[Y_d]$ for every $d$, hence every affine mean contrast $\theta$ is preserved; (iv)
\[
\boxed{\Id_\theta(p)\subseteq\Id_{\theta,m}(Tp)}.
\]
Any restriction expressed only through treatment-response types or their marginal distribution is preserved. If $R=|\mathcal R|$, the original latent LP has $n^JR$ variables, $nJK$ observation rows, and $Kn^JR$ observation-matrix nonzeros; after compression these become $m^JR$, $mJK$, and $Km^JR$.
\end{theorem}

\begin{corollary}[Finite feature vectors]\label{cor:features}
	Let $\phi_1,\ldots,\phi_H$ be numerical outcome features and define
	$\Phi_g\in\R^{n\times H}$ and $\Phi_r\in\R^{m\times H}$ by
	\[
	\Phi_g(y,h)=\phi_h(g_y),
	\qquad
	\Phi_r(a,h)=\phi_h(r_a).
	\]
	If $T$ is column stochastic and
      $
	\Phi_r^TT=\Phi_g^T,
	$
	then the product lift preserves
	\[
	\E_{\bar q}[\phi_h(\bar Y_d)]
	=
	\E_q[\phi_h(Y_d)]
	\]
	for every feature $h$ and treatment $d$, hence any affine target built from
	these finitely many moments. Identified-set inclusion and treatment-response
	preservation follow exactly as in Theorem~\ref{th:finiteiv}. This statement
	is conditional on the existence of such a kernel; it does not claim that
	arbitrary collections of moments admit nontrivial compression.
\end{corollary}

\paragraph{Why the causal certificate holds.}
Consider any original feasible latent model $q$ with
$Aq=p$. The product lift applies the same stochastic
outcome map to each potential outcome while preserving
the treatment-response pattern. Since the columns of
$T$ sum to one, summing over unobserved transformed
outcomes reproduces the compressed observed law.
Mean preservation gives
$
\begin{aligned}
	\bar p_{adz}&=\sum_y T_{ay}p_{ydz},\quad
	\E_{\bar q}[\bar Y_d]&=\E_q[Y_d].
\end{aligned}
$
Thus every original compatible model has a compressed
counterpart with the same causal target. This proves
the identified-set inclusion in Theorem~\ref{th:finiteiv}.
The compressed interval is an \emph{outer bound}:
it contains every original compatible effect and may
include additional values. Appendix~\ref{app:finiteproof}
provides the complete proof.
 
\paragraph{Nonlinear targets and restrictions.}
Independence and mean preservation imply
$\E_{\bar q}[\bar Y_0\bar Y_1]=\E_q[Y_0Y_1]$.
Thus the product lift preserves cross-world
covariance and polynomial restrictions such as
$\operatorname{Cov}(Y_0,Y_1)=0$, which can make
the IV feasible set nonconvex.
More generally, let $\Psi$ be a target and
$\mathcal H$ restrictions expressed solely
through preserved mixed moments.
Proposition~\ref{prop:nonlinear}
(Appendix~\ref{app:nonlinear-moments})
proves original-to-compressed identified-set
inclusion, exhibits fixed-observation
nonconvexity, and states the preservation boundary.

\subsection{Why barycentric weights are not arbitrary}
The previous construction uses one common outcome map
for every potential outcome and applies that map
independently to each coordinate. We call this the
\emph{shared coordinatewise product-kernel class}.
Within this class, we can characterize which
mean-preservation conditions are necessary, rather
than merely sufficient.
For a column-stochastic $T$, define
$
f_y=\sum_a r_aT_{ay},
\quad
e_y=f_y-g_y.
$

\begin{theorem}[Necessity and local uniqueness]\label{th:necessity}
Fix the shared product kernel in Eq.~\eqref{eq:productlift}. For a nonconstant affine target $\gamma+\sum_d\alpha_d\E[Y_d]$, preservation for every latent distribution is equivalent to
\[
\sum_{d=0}^{J-1}\alpha_de_{y_d}=0\quad\text{for every }(y_0,\ldots,y_{J-1}).
\]
If $\sum_d\alpha_d\ne0$, then $f_y=g_y$ for every $y$. If $\sum_d\alpha_d=0$, then $f_y=g_y+\kappa$ for one common $\kappa$. In particular, ATE preservation permits only a common shift. If retained values lie in $[g_0,g_{n-1}]$ and include both global endpoints, then $\kappa=0$. If $f_y=g_y$ and column $y$ is supported only on retained endpoints $l_y<h_y$, its probabilities are uniquely
\begin{equation}
T_{l(y),y}=\frac{h_y-g_y}{h_y-l_y},\qquad T_{h(y),y}=\frac{g_y-l_y}{h_y-l_y}.
\label{eq:bary}
\end{equation}
\end{theorem}

\begin{corollary}[Nontrivial exact mean-preserving reduction requires stochasticity]\label{cor:deterministic}
Assume the stronger pointwise mean-preservation condition $r^TT=g^T$ with strictly distinct original values $g_0,\ldots,g_{n-1}$. If $T$ is deterministic, so each column contains one unit entry, then the image of column $y$ must be a retained value equal to $g_y$. Consequently every original outcome value must be represented distinctly and $m\ge n$; a strict support reduction $m<n$ is impossible. Thus stochastic splitting is necessary for nontrivial support reduction under the mean-preserving certificate of Theorem~\ref{th:finiteiv}.
\end{corollary}

\paragraph{Proof mechanism.}
Test preservation on point-mass latent laws. Their target error is
$\sum_d\alpha_de_{y_d}$. If $s=\sum_d\alpha_d\ne0$, setting every coordinate
to the same $y$ yields $se_y=0$. If $s=0$, comparing two tuples that differ
in a coordinate with nonzero coefficient yields $e_y=e_{y'}$, hence a common
$\kappa$. At the global minimum, convexity gives $f_0\ge g_0$ and therefore
$\kappa\ge0$; at the maximum, $f_{n-1}\le g_{n-1}$ gives $\kappa\le0$.
Thus endpoint retention forces $\kappa=0$. With only $l_y,h_y$ available,
column stochasticity leaves one free weight and the equation
$(1-w)l_y+wh_y=g_y$ has the unique solution in Eq.~\eqref{eq:bary}.
The claim is intentionally scoped to a shared coordinatewise product kernel;
arbitrary joint latent transformations can create cancellations not available
in this class.

\paragraph{Complexity separation.}
With two-endpoint barycentric splitting,
each outcome-map column has at most two
nonzeros, and transforming the observed law
costs $O(nJK)$. The latent representation
has $m^JR$ rather than $n^JR$ variables;
for unrestricted binary IV these counts
are $4m^2$ versus $4n^2$.
The exact analytical formula similarly
replaces $N(n)$ with $N(m)$.
This reduces a valid outer-bounding
surrogate without circumventing lower
bounds for the original sharp formula
or implying universal LP runtime gains.

\section{What is lost: sharpness, and how far validity extends}
\label{sec:sharpness}
\paragraph{How much precision does compression lose?}
A valid compressed interval can be wider than the
original sharp interval. We call the additional
width \emph{sharpness loss}. It measures the extra
uncertainty introduced by using a smaller
representation, separately from uncertainty
already present in the original causal model. For a binary-treatment ATE, write the original
sharp interval as $I(p)=[L(p),U(p)]$ and the
compressed interval as
$I_m(Tp)=[L_m(Tp),U_m(Tp)]$.
Theorem~1 guarantees
$
L_m(Tp)\le L(p)\le U(p)\le U_m(Tp).
$
The following results quantify this additional
width and show how refinement can reduce it. An LP dual assigns coefficients to the constraints
linking latent causal models to observed probabilities.
These coefficients describe the sensitivity of an
optimized bound to changes in those probabilities.

Let $\lambda$ and $\eta$ be optimal dual coefficients
for the original lower- and upper-bound IV programs.
They provide the following bounds on the numerical
sharpness loss:
\begin{align}
	0\le L(p)-L_m(Tp)
	&\le \lambda^T(p-\widetilde p),
	\label{eq:dualLmain}\\
	0\le U_m(Tp)-U(p)
	&\le \eta^T(\widetilde p-p).
	\label{eq:dualUmain}
\end{align}

Define the probability-weighted expected displacement
\[
\rho_T(p)
=
\sum_{y,d,z}
p_{ydz}
\sum_a T_{ay}|g_y-r_a|.
\]
If the optimal dual coefficients are Lipschitz across retained intervals with
constants $K_L$ and $K_U$, then the two endpoint losses are bounded by
$K_L\rho_T(p)$ and $K_U\rho_T(p)$. Let $\Delta$ denote the mesh size, i.e. the largest numerical diameter of any retained-support interval. Two-endpoint barycentric splitting gives $\rho_T(p)\le\Delta$, and therefore
\[
d_H\!\left(\Id(p),\Id_m(Tp)\right)\le\max(K_L,K_U)\Delta,
\qquad
\width(\Id_m(Tp))-\width(\Id(p))\le(K_L+K_U)\Delta,
\]
where $d_H$ is Hausdorff distance between intervals. Here, the mesh size $\Delta$ is the largest numerical
gap between consecutive retained support values.
The constants $K_L$ and $K_U$ describe the sensitivity
of the original optimal dual solutions on those
intervals. Consequently, these inequalities provide
instance-specific numerical sharpness bounds. The dual analysis characterizes the
representation error, but these numerical
sharpness-loss bounds generally require
optimal dual solutions of the original
problem (Appendix~\ref{app:dual}).
They are therefore not claimed to be
cheap surrogate-only gap certificates. In contrast, the decision-stopping
rule below uses only a certified
outer interval on the compressed
problem. It can establish the
original threshold conclusion
without computing the original
optimal dual.

\begin{theorem}[A small retained-support mesh alone cannot
	guarantee a small sharpness loss]\label{th:negative}
For every $0<\varepsilon<1/2$, there is a feasible four-outcome binary-IV law on $(0,\varepsilon/2,\varepsilon,1)$ whose original ATE is point identified, while barycentrically compressing the first three outcomes to $(0,\varepsilon)$ produces a surrogate interval of width exactly one. Therefore no support-uniform $f(\Delta)\to0$ can bound sharpness loss using mesh alone.
\end{theorem}
The construction and endpoint attainability are proved in Appendix~\ref{app:counter}. The positive counterpart is an anytime certificate.
\paragraph{Interpretation.}
The counterexample has an original ATE identified
at a single value, yet its compressed interval has
width one. The affected outcome values can be made
arbitrarily close together. Thus small numerical distances between retained
outcomes alone do not ensure tight causal bounds.
The distribution of observed probability mass
and the IV restrictions also matter. This motivates
adaptive refinement based on the observed data.

\begin{proposition}[Anytime certified nested refinement]\label{prop:anytime}
Let $T_1,\ldots,T_L$ be valid target-preserving compression maps such that $T_\ell=R_\ell T_{\ell+1}$ for column-stochastic target-preserving refinement maps $R_\ell$. Then
$
\Id_1(T_1p)\supseteq\Id_2(T_2p)\supseteq\cdots\supseteq\Id_L(T_Lp)\supseteq\Id(p).
$
For ordered finite support, take retained endpoint knots and repeatedly add an unretained original support point, using barycentric interpolation between adjacent knots. Every step satisfies the factorization above. After at most $n-2$ additions all support points are retained, $T_L=I$, and $\Id_L=\Id(p)$.
\end{proposition}

\begin{proposition}[Composition with certified outer optimization]\label{prop:outercomposition}
For disconnected target sets, the exact interval statements below refer to their closed interval hulls. 
For refinement level $\ell$, let $\mathcal B_\ell$ be any certified outer interval satisfying $\Id_\ell(T_\ell p)\subseteq\mathcal B_\ell$; $\mathcal B_\ell$ may come from an incomplete anytime optimizer. Define $\mathcal C_1=\mathcal B_1$ and $\mathcal C_\ell=\mathcal C_{\ell-1}\cap\mathcal B_\ell$. Then
$
\Id(p)\subseteq\mathcal C_L\subseteq\cdots\subseteq\mathcal C_2\subseteq\mathcal C_1.
$
For the nested maps of Proposition~\ref{prop:anytime}, if every surrogate is solved exactly, $\mathcal C_\ell=\Id_\ell(T_\ell p)$. If the final map is the identity and its solve is exact, $\mathcal C_L=\Id(p)$.
\end{proposition}

\paragraph{Corollary (Certified decisions for the
	original causal target).}
Let
$
I(p)=[L(p),U(p)]
$
be the original sharp identified interval, and let
$C_\ell=[a_\ell,b_\ell]$ be the certified interval
returned after refinement level $\ell$. For any prespecified threshold $\tau$,
\begin{equation}
	\label{eq:original-threshold-decision}
	\boxed{
		\begin{aligned}
			a_\ell>\tau
			&\quad\Longrightarrow\quad L(p)>\tau,\\
			b_\ell<\tau
			&\quad\Longrightarrow\quad U(p)<\tau.
		\end{aligned}
	}
\end{equation}

Either condition certifies the corresponding
threshold conclusion for every causal effect
compatible with the original IV model.

\emph{Proof.}
By Theorem~1 and Proposition~7,
$
I(p)\subseteq C_\ell.
$
Hence
$
a_\ell\le L(p)\le U(p)\le b_\ell,
$
which proves both implications.
The running-intersection construction preserves
the inclusion at every subsequent refinement
level. \hfill$\square$

\paragraph{Decision stopping and anytime refinement.}
Algorithm~\ref{alg:anytime} constructs the
barycentric map, compresses the observed law,
bounds the target, and intersects successive
outer intervals before testing a stopping rule.
For nonlinear queries, $\Psi$ and $\mathcal H$
must depend only on the preserved mixed moments;
the solver evaluates the same formulas on the
compressed support and returns a globally valid
outer interval, even if optimization is incomplete.
The interlevel lift preserves these moments, so
interval nesting and original-target containment
remain valid (Appendix~\ref{app:nonlinear-moments}).
At $\tau=0$, the rule certifies an ATE sign without
original optimal duals; it does not estimate the
remaining sharpness loss.

\begin{figure}[tb]
\refstepcounter{algorithm}\label{alg:anytime}
\hrule\medskip
\noindent\textbf{Algorithm \thealgorithm. Anytime certified compression}\par
\smallskip
\noindent Given the observed law $p$, ordered support $g$ of size $n\ge2$, response class $\mathcal R$, target $\Psi$, restrictions $\mathcal H$, refinement policy $\pi$ and a stopping rule, initialize $S=\{0,n-1\}$, $\mathcal C=\mathbb R$ and $\ell=1$.
\begin{enumerate}
\item Construct the barycentric map $T_S$ and compute $\bar p=T_Sp$.
\item Obtain a valid outer interval $\mathcal B=\mathsf{SolveOuter}(\bar p,S,\mathcal R;\Psi,\mathcal H)$. Intersect $\mathcal C$ with $\mathcal B$ and report $(S,\mathcal C)$.
\item Stop if $|S|=n$ or $\mathsf{Stop}(\ell,S,\mathcal C)$ holds. Otherwise add the unretained index $\pi(p,S,\mathcal B)$ to $S$, increment $\ell$ and return to step 1.
\end{enumerate}
\hrule
\end{figure}

\paragraph{Refinement policies.}
Geometric refinement targets large support gaps;
mass-weighted and observable-displacement ($\rho$)
policies use observed masses, while compressed-dual
refinement uses current surrogate-LP sensitivity.
Each adds an original support point, preserving
nested validity; intersecting outer intervals
remains safe with incomplete optimization
(Appendix~\ref{app:anytime}).

\subsection{Nonasymptotic finite-sample outer inference}
Let $C_{ydz}$ be observed counts and $N_z=\sum_{y,d}C_{ydz}$. Fix a confidence error level $\delta\in(0,1)$. For every cell in a nonempty instrument stratum,
construct a two-sided Clopper--Pearson interval $[\ell_{ydz},u_{ydz}]$ with error probability $\delta/(nJK)$ \citep{clopperpearson1934}. Conditional on $(N_z)_z$, a union bound gives simultaneous coverage of every population cell with probability at least $1-\delta$. Define the sample-robust target interval by optimizing over latent laws whose implied observed probabilities lie inside this box. When $N_z=0$, its cellwise confidence intervals
are taken to be $[0,1]$, retaining valid
conditional coverage.

\begin{theorem}[Finite-sample outer validity after compression]\label{th:finite}
Assume independent sampling within instrument arms conditional on arm sizes and a fixed, prespecified finite outcome grid. Let $[\ell,u]$ be the simultaneous cell-probability box above, and let $[L_N,U_N]$ be the target range over all admissible latent laws satisfying $\ell\le Aq\le u$. For any $T$ satisfying Theorem~\ref{th:finiteiv}, define $\bar\ell=T\ell$ and $\bar u=Tu$ cellwise and let $[\bar L_N,\bar U_N]$ be the analogous compressed robust interval. Then, conditional on $(N_z)_z$,
\[
\Pr\!\left(\Id_\theta(p)\subseteq[L_N,U_N]\right)\ge1-\delta,
\qquad
\Pr\!\left(\Id_\theta(p)\subseteq[\bar L_N,\bar U_N]\right)\ge1-\delta.
\]
\end{theorem}
\paragraph{Proof.}
On the simultaneous event $\ell\le p\le u$, every population latent law with $Aq=p$ is feasible for the original robust LP, so the entire population identified set is contained in $[L_N,U_N]$. Because $T\ge0$, the same event implies $T\ell\le Tp\le Tu$. Theorem~\ref{th:finiteiv} maps every population-feasible $q$ to a compressed latent law with observed distribution $Tp$ and the same target, so the same target values lie in $[\bar L_N,\bar U_N]$. The simultaneous event has probability at least $1-\delta$. \paragraph{Meaning of the confidence guarantee.}
Theorem~8 accounts for uncertainty in the observed
cell probabilities. With probability at least
$1-\delta$, the resulting compressed interval
contains the entire population identified set,
including every causal effect compatible with
the true observed law. The original construction uses separate exact
binomial confidence intervals and a union bound
over observed cells. This makes the guarantee
This makes the guarantee
simple to verify, while the resulting robust
ATE interval can be relatively wide. We quantify
this conservatism below and investigate
tighter simultaneous confidence regions
in Appendix~\ref{app:confidence-pushforward}.

\section{Experiments}
\label{sec:experiments}

\paragraph{Evaluation measures.}
\emph{Validity} means containment of the original
identified set. For an original interval of
positive width, \emph{relative sharpness loss} is
$\big(\width(I_m)-\width(I)\big)/\width(I)$;
for point identification we report absolute
excess width. \emph{Decision certification}
tests whether the outer interval excludes a
prescribed threshold. These measures distinguish
correctness, precision, and practical utility.
All LP endpoints undergo primal, dual, and
gap checks; timing comparisons use serial,
single-thread, fresh-process executions
unless otherwise specified. Speedups compare the implementations tested, without claiming optimality over possible exact algorithms. Repetitions measure timing variation on the same designs.

\paragraph{Validity and sharpness stress tests.}
Across 2,740 feasible finite-IV populations we solve the exact original and compressed LPs, explicitly form the product-lifted latent law, and independently verify observation commutation, every $\E[Y_d]$, affine-target preservation, treatment-response marginals, containment, and solver certificates. The resulting 13,660 compressed intervals contain the exact original interval in all 13,660 cells. This includes $(K,J,n)=(3,2,48),(4,2,40),(3,3,12)$ and a monotone treatment-response $(3,3,16)$ suite. The adversarial $(3,2,48)$ family is designed to find poor sharpness rather than validity failures; it reaches 63.65\% relative width inflation, and at $M=32$ its worst case remains 20.48\% wider. Full configuration-level results are in Appendix~\ref{app:population-exp}.

\paragraph{Clean binary exact-vs-compressed timing.}
Fixtures are built before timing. Each $(\text{case},\text{method},\text{repeat})$ runs in a fresh subprocess with Basic Linear Algebra Subprograms (BLAS) libraries and solver threads fixed to one and no case running concurrently. For each case/repetition, the exact reference is the fastest successfully certified backend among full and reduced primal formulations using the HiGHS linear-programming solver, a reduced HiGHS dual formulation, and one-thread Gurobi dual-simplex reoptimization. Six cases (three nonadversarial, three strong-IV) are repeated five times, giving 30 paired measurements per $(n,M)$. Table~\ref{tab:timing} reports $M=32$. A separate fixed-resolution stress test reaches $n=10^7,M=8$: compression plus the certified surrogate LP takes 0.879 s and 759 MB peak resident-set size (RSS). The corresponding original binary latent formulation would have $4\times10^{14}$ variables; no exact solve at that scale is attempted or used to claim an empirical speedup. Binary validation additionally gives 972/972 barycentric containment, while nearest endpoint rounding contains only 4/162 strong-IV intervals.

\begin{table}[t]
\centering\small
\caption{Contention-free fresh-process binary-IV timing at $M=32$; 30 paired measurements per row. Sharpness uses the same paired cases. IQR denotes the interquartile range (25th--75th percentile), and p90 denotes the 90th percentile.}
\label{tab:timing}
\begin{tabular}{rrrrr}
\toprule
$n$ & median speedup & speedup IQR & median inflation & p90 inflation\\
\midrule
128 & $12.94\times$ & 11.97--14.72 & 0.77\% & 8.70\%\\
256 & $70.99\times$ & 65.73--80.19 & 0.67\% & 7.01\%\\
512 & $236.17\times$ & 201.31--570.74 & 0.50\% & 4.96\%\\
\bottomrule
\end{tabular}
\end{table}

\begin{figure}[t]
\centering
\includegraphics[width=.98\linewidth]{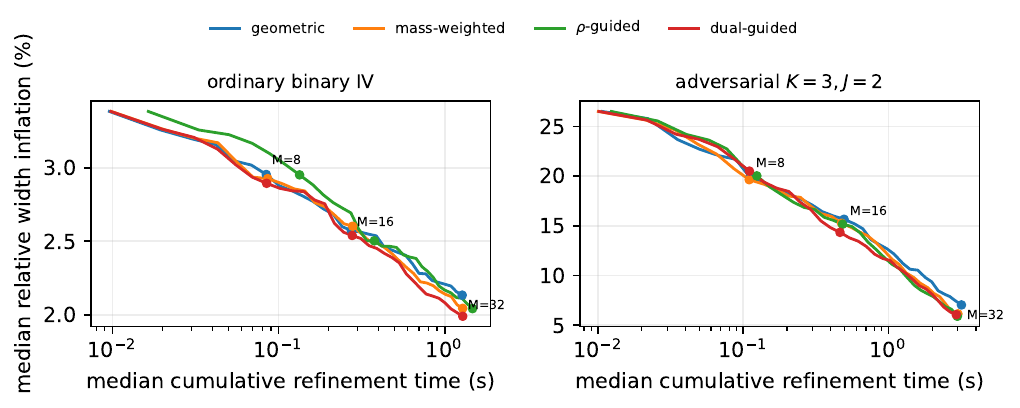}
\caption{Anytime certified refinement. Each point is the median across matched instances at one retained support size; labeled points are $M\in\{8,16,32\}$. All four curves are nested certified trajectories, so additional computation cannot widen the exact surrogate interval. Adaptive policies give modest gains on nonadversarial (ordinary) cases and larger gains on the adversarial family.}
\label{fig:anytime}
\end{figure}

\paragraph{Anytime and adaptive certified refinement.}
Four nested refinement policies are compared on
36 ordinary binary-IV populations, 24 targeted
hard populations, and the empirical benchmark.
The 7,692 refinement states show no numerical
monotonicity violation. At $M=32$, geometric
and dual-guided refinement yield $2.13\%$
and $1.99\%$ median width inflation on
ordinary cases. On the hard family,
geometric and $\rho$-guided refinement
yield $7.04\%$ and $5.90\%$, respectively.
These gains are instance-dependent;
all policies retain the same
outer-validity guarantee.
Figure~\ref{fig:anytime} shows the
runtime--sharpness tradeoff.

\paragraph{Can compression certify a useful
	decision before recovering sharp bounds?}
We evaluate this question using a targeted family
built by perturbing the sharpness counterexample
in Theorem~5. The experiment includes
nonzero compression losses and compares
refinement methods on the same original IV laws. For each case, the exact original LP determines
whether the ATE sign is identifiable. Each
compressed method independently attempts to
certify that sign using its own outer interval.

\begin{table}[t]
	\centering
	\small
	\caption{Certified ATE signs at retained support
		$M=8$ on a targeted hard IV family. The
		denominator counts original sign-identifiable
		cases.}
	\label{tab:hard-decision-summary}
	\begin{tabular}{ccccc}
		\hline
		$n$ & Geometric & Mass-weighted
		& $\rho$-guided & Identifiable \\
		\hline
		48 & 12 & 72 & 80 & 80 \\
		96 & 6 & 122 & 114 & 144 \\
		\hline
	\end{tabular}
\end{table}

At $n=48$, $\rho$-guided refinement
certifies all 80 identifiable signs,
compared with 12 under geometric
refinement. At $n=96$, mass-weighted
refinement certifies 122 of the 144
identifiable signs, compared with 114
under $\rho$-guided refinement and
six under geometric refinement.

A separate fresh-process experiment
compares complete time to certified
decision against exact IV LP methods,
including sign-first baselines.
On the $n=48$ hard family, with
maximum retained support $M=16$,
mass-weighted refinement certifies
240/240 repeated decisions.
Its median paired runtime ratio
relative to the fastest certified
exact sign-first baseline is
$3.199\times$, conditional on
successful certification. On these runs the median compressed time was $0.0183$ seconds and the median reference time was $0.0871$ seconds. The median of paired ratios differs from the ratio of these medians. The experiment uses 80 constructed
populations with three timing
repetitions each. Its design,
abstention counts, absolute timings,
and solver comparisons are reported
in Appendix~\ref{app:decision-benchmark}.

\paragraph{Clean multivalued-IV timing.}
The variable-count reduction predicted by Theorem~\ref{th:finiteiv} also produces real gains beyond binary IV. We run a separate serial fresh-process, one-thread timing phase on three cases with three repeats each (nine paired measurements per row). Table~\ref{tab:nonbinary} reports the most compressed tested resolution for each setting; the full resolution sweep is in Appendix~\ref{app:nonbinary}. All 108 clean timing jobs pass solver certification, with maximum primal/dual/gap diagnostic below $10^{-15}$.
\begin{table}[t]
\centering\small
\caption{Representative multivalued-IV clean timing. Variable reduction is exact latent-variable count reduction $(n/m)^J$; inflation is relative to the exact original interval.}
\label{tab:nonbinary}
 
\begin{tabular}{lrrrr}
\toprule
setting & $M$ & variable reduction & median speedup & median inflation\\
\midrule
$(3,2,48)$ & 8 & 36.0$\times$ & 12.8$\times$ & 4.36\% \\
$(3,3,12)$ & 6 & 8.0$\times$ & 8.0$\times$ & 0.47\% \\
$(4,2,40)$ & 8 & 25.0$\times$ & 18.7$\times$ & 4.08\% \\
\bottomrule
\end{tabular}

\end{table}

\paragraph{Analytical-representation barrier.}
Direct enumeration verifies
Eq.~\eqref{eq:termcount} for $n=2,\ldots,8$;
the count grows to $2.31\times10^{19}$
at $n=32$, whereas a fixed $m=8$
surrogate has 80,900 pieces.
This concerns symbolic output size,
not universal pointwise LP runtime.

\paragraph{Nonlinear causal-bound computation.}
We evaluate cross-world covariance bounds
using matched original and compressed
finite-IV representations.
Table~\ref{tab:nonlinear-main} summarizes
six $n=64,M=8$ population instances.
Both representations establish the
exploratory threshold $\tau=0.135$
in all six cases. The compressed bounds are less sharp:
at $\tau=0.132$, direct SCIP certifies
6/6 original versus 5/6 compressed
instances. In one $n=128$ pilot,
compressed SCIP certifies $\tau=0.135$
within the solver budget, while
original SCIP is inconclusive;
original-resolution HiGHS remains
conclusive.

Appendix~\ref{app:nonlinear-exp} and
Fig.~\ref{fig:nonlinear-scip-paired}
report the individual bounds,
solver statuses, and timing protocols.
These comparisons use nonlinear
outer-bound optimization, not the
AutoBounds front-end.

\begin{table}[t]
	\centering
	\small
	\caption{Matched nonlinear covariance
		experiments at $n=64,M=8$ (six seeds).
		Times are original/compressed medians;
		ratios are medians of paired speedups.
		Both counts instances whose
		solver-reported upper bounds certify
		$\theta_{\rm cov}<0.135$ in both
		representations.}
	\label{tab:nonlinear-main}
	\begin{tabular}{lrrrr}
		\toprule
		Solver & Orig. (s) & Comp. (s)
		& Ratio & Both\\
		\midrule
		SCIP & 25.80 & 12.45
		& $1.52\times$ & 6/6\\
		HiGHS LP & 6.36 & 0.0896
		& $70.77\times$ & 6/6\\
		\bottomrule
	\end{tabular}
\end{table}

\paragraph{Finite-sample coverage.}
We first evaluate Theorem~8 on 12 feasible
$(K,J,n)=(3,2,16)$ populations, with
100 independent samples per population
at each of $N\in\{500,1000,5000\}$.
All configurations attain 1200/1200
empirical coverage at nominal 95\%.
This high coverage is consistent with conservative intervals.

\paragraph{How conservative are the intervals?}
We compare the cellwise
Clopper--Pearson/Bonferroni (CP)
procedure with a DKW confidence region
that simultaneously bounds cumulative
probabilities of the observed categories. In a separate experiment with
1,200 replications per sample size,
the mean robust ATE interval widths
at $N=500$ are $1.0881$ for CP and
$0.6154$ for DKW, a $43.4\%$ reduction.
At $N=5000$, the corresponding widths
are $0.5120$ and $0.3700$, a
$27.7\%$ reduction.
Both procedures have nonasymptotic
simultaneous-coverage guarantees.
Appendix~\ref{app:confidence-pushforward}
provides the complete comparison.

\paragraph{Inference after compression.}
The confidence-region pushforward
extends these guarantees to compressed
IV models. In the compressed-DKW
experiment at $N=500$, the mean
original-grid DKW width is $0.6128$,
compared with $0.6134$ for
$\rho$-guided compression at $M=8$.
The corresponding widths at $N=1000$
are $0.5105$ and $0.5109$.
This experiment measures the additional
width due to compression separately
from sampling uncertainty.

\paragraph{Public job-training application.}
We use randomized training assignment,
training receipt, and a sample-defined
finite-support transformation of
30-month earnings in the public JTPA data
(9,223 observations; 113 outcome values).
The original robust ATE interval using a nominal 95\% box is
$[-42{,}726,58{,}042]$.
At $M=32$, compression increases interval
width by $0.14\%$ and reduces measured
bound-computation time from $0.949$
to $0.028$ seconds.
The earnings bins and their values were learned from these same records. This is a timing and width comparison. The fixed-grid theorem does not establish 95\% population coverage for this preprocessing. The original LP already takes under a second. Appendix~\ref{app:jtpa}
specifies the preprocessing, estimand,
confidence construction, and complete
support-resolution sweep.

\section{Conclusion}
\label{sec:discussion}
We establish model-level finite-IV outcome compression
that preserves designated causal targets while
outer-enclosing their original identified sets.
Nested refinement supports certified threshold
conclusions without original optimal duals;
the sharpness counterexample explains why the
surrogate bounds can be conservative.
The product lift also preserves selected nonlinear
mixed-moment targets and polynomial restrictions,
including a nonconvex zero-covariance example.
Finite-sample confidence-region pushforwards retain
coverage under admissible data-dependent compression.
Matched LP and nonlinear experiments demonstrate
computational benefits while exposing sharpness loss.
General nonlinear causal graphs and cheap
surrogate-only sharpness-gap estimates remain
outside our guarantees.

\paragraph{When to use compression.}
If the original LP is cheap and both sharp endpoints are required, solve it directly. The most favorable use case is a large latent representation and a decision that can be settled before full refinement. The sign experiments show that the choice of knots can matter more for a threshold decision than for median interval width. If the threshold remains inside the interval, report an inconclusive result or refine. A certificate of containment alone gives no estimate of the remaining loss of sharpness.

\paragraph{Reproducibility.}
The source code, experimental results and reproduction
scripts are publicly available at
\url{https://github.com/irmaan/Causal_Partial_Identification}.
The appendix specifies the populations, timing conventions,
numerical tolerances and solver comparisons.
The mathematical certificates assume exact arithmetic.
The experiments use numerical feasibility and duality
checks, without directed rounding.

\section*{Ethics statement}
The simulation studies use synthetic population laws. The empirical benchmark uses an openly released JTPA dataset under its stated CC BY-NC 4.0 license; no new data were collected and no individual-level decisions are made. The empirical analysis is methodological: it demonstrates the finite-support IV certificate and should not be interpreted as a new substantive policy evaluation of JTPA. Causal interpretation still depends on the stated IV assumptions.

\section*{Use of AI tools}
AI tools assisted with literature search, editing, and mathematical check. The author is responsible for the contents.
\clearpage
\bibliography{references}
\bibliographystyle{plainnat}

\clearpage
\appendix
\section{Complete proofs, generalization, and claim boundaries}\label{app:proofs}

\subsection{Generic linear lifting principle}
Let $\mathcal Q$ and $\bar{\mathcal Q}$ be latent model classes,
$A$ and $\bar A$ their observation maps,
$T$ a linear map between observed distributions,
and $c^Tq,\bar c^T\bar q$ scalar linear targets.
Let $S:q\mapsto\bar q$ be a linear map between latent representations.
If
\[
S\mathcal Q\subseteq\bar{\mathcal Q},\qquad \bar A S=TA,\qquad \bar c^TS=c^T,
\]
then every $q\in\mathcal Q$ with $Aq=p$ maps to $Sq\in\bar{\mathcal Q}$ with observation $Tp$ and identical target. Therefore
\[
\{c^Tq:q\in\mathcal Q,Aq=p\}\subseteq
\{\bar c^T\bar q:\bar q\in\bar{\mathcal Q},\bar A\bar q=Tp\}.
\]
Convexity is unnecessary for identified-set
inclusion. For the standard affine finite-IV
model with convex latent feasibility constraints,
the target-value set is a compact interval.
Under nonlinear moment restrictions,
the feasible-model set may be nonconvex,
and the target-value set need not be an
interval. In that case we report valid
interval enclosures of its extrema.
The lifting certificate remains one-sided
and sufficient; not every stochastic
observation map admits a compatible
causal latent lift.

\subsection{Finite-IV product lift: complete proof}\label{app:finiteproof}
Let $\mathcal Y=\{0,\ldots,n-1\}$ index numerical outcomes $g_y$, $\mathcal D=\{0,\ldots,J-1\}$, and $\mathcal Z=\{0,\ldots,K-1\}$. Let $\mathcal R\subseteq\mathcal D^K$ be an arbitrary allowed treatment-response class. A latent type is $(\mathbf y,\mathbf d)\in\mathcal Y^J\times\mathcal R$, with probability $q_{\mathbf y,\mathbf d}$. Consistency, exclusion, and random assignment of $Z$ imply
\[
p_{ydz}=\sum_{\mathbf y',\mathbf d'}q_{\mathbf y',\mathbf d'}
\mathbf1\{d'_z=d\}\mathbf1\{y'_d=y\}.
\tag{A.1}
\]
Let $T\in\mathbb R^{m\times n}$ be column stochastic and let $r\in\mathbb R^m$. Define
\[
\bar q_{\mathbf a,\mathbf d}
=\sum_{\mathbf y}q_{\mathbf y,\mathbf d}\prod_{h=0}^{J-1}T_{a_hy_h}.
\tag{A.2}
\]
Nonnegativity is immediate. Summing over all $\mathbf a$ gives
\[
\sum_{\mathbf a}\bar q_{\mathbf a,\mathbf d}
=\sum_{\mathbf y}q_{\mathbf y,\mathbf d}
\prod_h\sum_{a_h}T_{a_hy_h}
=\sum_{\mathbf y}q_{\mathbf y,\mathbf d}.
\tag{A.3}
\]
Hence total mass and the complete treatment-response marginal are preserved. In particular, if the original model assigns mass only to $\mathcal R$ (e.g. a monotone/admissible compliance class), the surrogate does too; more generally any constraint expressed solely in that marginal remains exactly true.

For observation commutation, fix $(a,d,z)$ and use (A.1)--(A.2):
\begin{align*}
\bar p_{adz}
&=\sum_{\mathbf a',\mathbf d'}\bar q_{\mathbf a',\mathbf d'}
\mathbf1\{d'_z=d\}\mathbf1\{a'_d=a\}\\
&=\sum_{\mathbf y,\mathbf d'}q_{\mathbf y,\mathbf d'}\mathbf1\{d'_z=d\}
\sum_{\mathbf a'}\mathbf1\{a'_d=a\}\prod_hT_{a'_hy_h}\\
&=\sum_{\mathbf y,\mathbf d'}q_{\mathbf y,\mathbf d'}\mathbf1\{d'_z=d\}T_{a,y_d}
\prod_{h\ne d}\sum_{a_h}T_{a_hy_h}\\
&=\sum_yT_{ay}\sum_{\mathbf y,\mathbf d'}q_{\mathbf y,\mathbf d'}
\mathbf1\{d'_z=d\}\mathbf1\{y_d=y\}
=\sum_yT_{ay}p_{ydz}.
\end{align*}
Thus $\bar A S=TA$ index by index.

Now assume $r^TT=g^T$. For every potential-outcome coordinate $d$,
\begin{align*}
\E_{\bar q}[\bar Y_d]
&=\sum_{\mathbf a,\mathbf d'} r_{a_d}\bar q_{\mathbf a,\mathbf d'}\\
&=\sum_{\mathbf y,\mathbf d'}q_{\mathbf y,\mathbf d'}
\left(\sum_{a_d}r_{a_d}T_{a_dy_d}\right)
\prod_{h\ne d}\sum_{a_h}T_{a_hy_h}\\
&=\sum_{\mathbf y,\mathbf d'}q_{\mathbf y,\mathbf d'}g_{y_d}=\E_q[Y_d].
\end{align*}
Therefore every affine target $\gamma+\sum_d\alpha_d\E[Y_d]$ is unchanged. Combining commutation with target preservation proves the identified-set inclusion in Theorem~\ref{th:finiteiv}.

If $R=|\mathcal R|$, the original latent vector has $n^JR$ entries. There are $nJK$ observed cells. For each instrument value $z$, one latent type contributes to exactly one observed $(y,d)$ cell, so each latent column has exactly $K$ nonzeros and the observation matrix has $Kn^JR$ nonzeros. The surrogate counts replace $n$ by $m$. The unrestricted case has $R=J^K$. The binary unrestricted specialization yields $4n^2$ variables, $4n$ rows, and $8n^2$ nonzeros.

\paragraph{Finite vectors of preserved outcome features.}
Corollary~\ref{cor:features} follows by replacing the scalar numerical identity $r^TT=g^T$ with a finite feature identity. Write the $y$th original feature vector as $\Phi_g(y)\in\R^H$ and the $a$th retained feature vector as $\Phi_r(a)\in\R^H$. If
\[
\Phi_r^TT=\Phi_g^T,
\]
then for every feature coordinate $h$ and treatment coordinate $d$,
\begin{align*}
\E_{\bar q}[\phi_h(\bar Y_d)]
&=\sum_{\mathbf y,\mathbf d'}q_{\mathbf y,\mathbf d'}
\sum_a T_{a,y_d}\phi_h(r_a)\\
&=\sum_{\mathbf y,\mathbf d'}q_{\mathbf y,\mathbf d'}\phi_h(g_{y_d})
=\E_q[\phi_h(Y_d)].
\end{align*}
Observation commutation and the treatment-response marginal proof do not use the numerical outcome values, so they are unchanged. Hence every affine functional of the finitely many preserved feature moments has the same model-by-model value and inherits identified-set inclusion. Existence is a geometric condition: for each original state $y$, $\Phi_g(y)$ must lie in the convex hull of retained feature vectors used by column $y$. We do not claim that arbitrary feature collections admit a strict support reduction.

\paragraph{Composition with certified optimization.}
Suppose a downstream procedure returns a certified outer set $C(Tp)$ satisfying $\Id_{\theta,m}(Tp)\subseteq C(Tp)$. Theorem~\ref{th:finiteiv} immediately gives
\[
\Id_\theta(p)\subseteq\Id_{\theta,m}(Tp)\subseteq C(Tp).
\]
Thus certified representation reduction and certified approximate optimization compose without a new causal argument. This establishes validity of a compression-then-certified-optimizer pipeline; it does not imply that such a pipeline is always faster or tighter, which is an empirical question.

\subsection{Preservation of nonlinear causal
	moment restrictions}
\label{app:nonlinear-moments}

For a treatment-response vector
$\mathbf d\in\mathcal R$ and
$S\subseteq\{0,\ldots,J-1\}$, define
the stratum-specific mixed moment
\[
M_{\mathbf d,S}(q)
=
\sum_{\mathbf y}
q_{\mathbf y,\mathbf d}
\prod_{h\in S}g_{y_h}.
\]
For $S=\varnothing$, this is the
probability of treatment-response
stratum $\mathbf d$.

\begin{proposition}
	[Nonlinear mixed-moment preservation]
	\label{prop:nonlinear}
	Under the assumptions of
	Theorem~\ref{th:finiteiv}, the
	independent product lift preserves
	every such mixed moment:
	\[
	\bar M_{\mathbf d,S}(\bar q)
	=
	M_{\mathbf d,S}(q)
	\quad\text{for all }\mathbf d,S.
	\]
	
	Consequently, any polynomial equality
	or inequality in a finite collection
	of these moments is preserved
	model-by-model. Any designated
	target $\Psi(M(q))$ depending only
	on the preserved moment vector
	is also preserved.
	
	If the original and compressed
	IV models impose corresponding
	moment restrictions, every original
	feasible latent law has a compressed
	feasible counterpart with the same
	target value. Hence the original
	identified target-value set is
	contained in the compressed one,
	even when the restrictions or
	target make the bounding problem
	nonconvex.
\end{proposition}

\begin{proof}
	Insert the product lift from
	Eq.~\eqref{eq:productlift}:
	\begin{align*}
		\bar M_{\mathbf d,S}(\bar q)
		&=
		\sum_{\mathbf y}
		q_{\mathbf y,\mathbf d}
		\prod_{h\in S}
		\left(
		\sum_a r_aT_{a y_h}
		\right)
		\prod_{h\notin S}
		\left(
		\sum_a T_{a y_h}
		\right)\\
		&=
		\sum_{\mathbf y}
		q_{\mathbf y,\mathbf d}
		\prod_{h\in S}g_{y_h}\\
		&=
		M_{\mathbf d,S}(q).
	\end{align*}
	The second equality uses mean
	preservation and column stochasticity.
	
	Therefore every polynomial constraint
	expressed in these moments has the
	same value in the original and
	compressed latent models. The same
	holds for the designated target.
	
	By Theorem~\ref{th:finiteiv},
	observation commutes with the lift
	and admissible treatment-response
	patterns remain unchanged.
	Every original feasible model
	therefore maps to a compressed
	feasible model with the same
	target value, proving inclusion.
\end{proof}

\paragraph{Nonlinear covariance target.}
For binary treatment, define
\[
x=\E_q[Y_0],\qquad
y=\E_q[Y_1],\qquad
z=\E_q[Y_0Y_1].
\]
The cross-world covariance is
\[
\theta_{\rm cov}(q)=z-xy.
\]
All three moments are preserved;
hence covariance is preserved
exactly by the product lift.

Likewise, the nonlinear restriction
\[
z-xy=0
\]
is preserved. Thus the original
ATE can be bounded subject to
zero covariance while retaining
original-to-compressed outer
validity.

\paragraph{An explicit nonconvexity example.}
Consider binary outcomes and two
treatment-response strata:
never-takers $(D_0,D_1)=(0,0)$
and always-takers $(1,1)$.

Let $q^{(1)}$ place probability
$1/2$ on each of these types:
\[
(Y_0,Y_1,D_0,D_1)
=
(0,0,0,0),\qquad(1,0,1,1).
\]

Let $q^{(2)}$ place probability
$1/2$ on each of
\[
(0,1,0,0),\qquad(0,0,1,1).
\]

Both latent laws induce the same
observed IV distribution:
in each instrument arm, half
the population is untreated
with outcome zero, and half
is treated with outcome zero.

Each latent law satisfies
$\operatorname{Cov}(Y_0,Y_1)=0$.
Their equal mixture has
\[
\E[Y_0]=\E[Y_1]=\frac14,
\qquad
\E[Y_0Y_1]=0,
\]
and therefore
\[
\operatorname{Cov}(Y_0,Y_1)
=
-\frac1{16}.
\]
The zero-covariance feasible set
is thus nonconvex even when
the observed IV law is fixed.

\paragraph{Preservation boundary.}
For independent barycentric
splitting onto fixed endpoints,
the pointwise expectation of any
function of the transformed
potential outcomes equals its
multilinear interpolation over
the endpoint vertices.

For functions on a continuous
rectangular outcome domain,
preservation under every independent
two-endpoint barycentric split is
equivalent to multi-affinity on
that domain. Indeed, holding all but one coordinate fixed gives the affine interpolation identity on every segment in the remaining coordinate. Conversely, successive applications of that identity in each coordinate give the product weights at the vertices.

On a fixed finite original support,
the weaker requirement is agreement
with the corresponding multilinear
interpolant at the original support
tuples. Thus the general characterization
must not be read as a necessity theorem
for one fixed finite-grid experiment.

This is a classical interpolation
property. The causal consequence
here is the preservation of the
specified nonlinear moment
restrictions and target values
under the finite-IV latent lift.

In particular, first-moment
preservation does not automatically
preserve repeated-coordinate
moments such as $\E[Y_d^2]$:
splitting $1/2$ equally between
$0$ and $1$ changes the second
moment from $1/4$ to $1/2$.
The result therefore concerns
the stated preserved-moment
class, not arbitrary nonlinear
causal graphs.

\subsection{Necessity and uniqueness within a shared product outcome kernel}\label{app:necessity}
For a column-stochastic $T$, define
\[
f_y=\sum_a r_aT_{ay},\qquad e_y=f_y-g_y.
\]
Under the product lift, the difference between the surrogate and original affine mean target at a point-mass latent law with potential-outcome indices $(y_0,\ldots,y_{J-1})$ is exactly
\[
\sum_{d=0}^{J-1}\alpha_d e_{y_d}.
\tag{A.4}
\]
Because preservation is required for every latent distribution, point masses show necessity of (A.4)$=0$ for every tuple; linearity shows sufficiency.

Assume $\alpha$ is not identically zero. If $s=\sum_d\alpha_d\ne0$, choose $y_0=\cdots=y_{J-1}=y$. Then $s e_y=0$ for every $y$, so $e_y=0$ and $f_y=g_y$. If $s=0$, select a coordinate $d_\star$ with $\alpha_{d_\star}\ne0$. Compare two tuples that differ only at coordinate $d_\star$, taking values $y$ and $y'$. Subtracting their two instances of (A.4) yields
$\alpha_{d_\star}(e_y-e_{y'})=0$; hence $e_y=\kappa$ for all $y$. Conversely any common $\kappa$ makes (A.4) equal $\kappa\sum_d\alpha_d=0$. This proves the complete characterization. If all $\alpha_d=0$, the target is constant and imposes no condition on $T$.

For the binary ATE, $\alpha=(-1,1)$, so preservation for every latent distribution is equivalent to $f_y=g_y+\kappa$. Suppose every retained value lies in $[g_0,g_{n-1}]$ and the retained support contains both global endpoints. Since $f_{0}$ is a convex combination of retained values, $f_0\ge g_0$, hence $\kappa\ge0$. Likewise $f_{n-1}\le g_{n-1}$, hence $\kappa\le0$. Thus $\kappa=0$.

Finally suppose column $y$ is supported only on two retained numerical values $l_y<h_y$. Let $w$ be its mass on $h_y$. Column stochasticity gives mass $1-w$ on $l_y$, and exact mean preservation requires
\[
(1-w)l_y+wh_y=g_y.
\]
The unique solution is
\[
w=\frac{g_y-l_y}{h_y-l_y},\qquad 1-w=\frac{h_y-g_y}{h_y-l_y}.
\]
For a singleton $l_y=h_y=g_y$, unit mass is forced. Hence the barycentric rule is unique under local two-endpoint support.

\paragraph{Proof of Corollary~\ref{cor:deterministic}.}
If $T$ is deterministic and column stochastic, every column $y$ equals one basis vector $e_{a(y)}$. The strong mean-preservation equation $r^TT=g^T$ therefore reads
\[
r_{a(y)}=g_y\qquad\text{for every original support index }y.
\]
Because the original values $g_y$ are distinct, two different original indices cannot share one retained state: if $a(y)=a(y')$, then $g_y=r_{a(y)}=r_{a(y')}=g_{y'}$, a contradiction. Hence $y\mapsto a(y)$ is injective and $m\ge n$. If retained values are selected from the original support, every $g_y$ itself must be retained. Therefore deterministic strict support reduction is incompatible with the exact first-moment certificate. This claim uses the strong equation $r^TT=g^T$; ATE preservation alone, before endpoint anchoring, permits the common-shift freedom characterized above.

This is not universal necessity among arbitrary causal compressions. If one allows a joint latent transformation that does not factor as one shared outcome kernel applied coordinatewise, different potential-outcome coordinates can be coupled so target errors cancel. Likewise coordinate-specific kernels can have additional degrees of freedom. The theorem therefore answers ``why barycentric?'' only inside the explicitly stated shared product-kernel/local-support class.

\subsection{Binary-IV latent program}
For the sharpness theory below specialize to $J=K=2$, unrestricted treatment-response types, and target $\E[Y_1-Y_0]$. Write
$q_{ijuv}=\Pr(Y_0=g_i,Y_1=g_j,D_0=u,D_1=v)$. The exact interval is
\[
 L(p)=\min_{q\ge0:Aq=p}c^Tq,\qquad
 U(p)=\max_{q\ge0:Aq=p}c^Tq,
\]
with $c_{ijuv}=g_j-g_i$. Finite-dimensional LP duality gives
\[
L(p)=\max_{A^T\lambda\le c}\lambda^Tp,\qquad
U(p)=\min_{A^T\eta\ge c}\eta^Tp.
\]
For the contiguous endpoint construction, $T\ge0$, $\mathbf1^TT=\mathbf1^T$, and $r^TT=g^T$, so Theorem~\ref{th:finiteiv} gives the unpadded outer interval.

\subsection{Dual interpolation certificate and conditional rate}\label{app:dual}
Let $E\in\{0,1\}^{n\times m}$ embed retained values back into the original support, and let $\widetilde p=ETp$ cellwise. Then
\[
 L_m(Tp)=L(\widetilde p),\qquad U_m(Tp)=U(\widetilde p).
\]
Indeed every surrogate model embeds in the original support with law $\widetilde p$. Conversely $T$ fixes every retained outcome, so compressing any model feasible for $\widetilde p$ returns law $Tp$ and preserves its target. Both target sets therefore coincide. This step uses that retained endpoints belong to the original support.

Choose any original optimal lower dual $\lambda$ and optimal upper dual $\eta$. Weak duality at $\widetilde p$, followed by the outer inclusion above, gives
\begin{align}
0\leq L(p)-L_m(Tp)&\leq \lambda^T(p-\widetilde p),\label{eq:dualL}\\
0\leq U_m(Tp)-U(p)&\leq \eta^T(\widetilde p-p).\label{eq:dualU}
\end{align}
Thus the right sides are nonnegative in exact arithmetic. Defining
$\mathcal J_Tv(y,d,z)=\sum_aT_{ay}v(i(a),d,z)$,
where $i(a)$ is the original index of retained state $a$, the first right side is exactly $\sum_{ydz}p_{ydz}(\lambda_{ydz}-\mathcal J_T\lambda(y,d,z))$, and the second is $\sum_{ydz}p_{ydz}(\mathcal J_T\eta(y,d,z)-\eta_{ydz})$. They are bounded by the corresponding weighted absolute interpolation errors.

Suppose there are optimal duals with
\[
|\lambda_{ydz}-\lambda_{i(a)dz}|\leq K_L|g_y-r_a|,\quad
|\eta_{ydz}-\eta_{i(a)dz}|\leq K_U|g_y-r_a|
\]
for every positive $T_{ay}$ and every $d,z$. Define
\[
\rho_T(p)=\sum_{ydz}p_{ydz}\sum_aT_{ay}|g_y-r_a|,\quad
\Delta=\max_{\text{bins }b}(h_b-l_b).
\]
For a point in a nonsingleton bin, its expected absolute displacement is
$2(g_y-l_y)(h_y-g_y)/(h_y-l_y)\leq(h_y-l_y)/2$. Because each conditional law $p(\cdot,\cdot\mid z)$ sums to one and $K=2$ in this binary-IV subsection,
\[
\sum_{y,d,z}p_{ydz}=2.
\]
Therefore $\rho_T(p)\leq\Delta$. Equations~\eqref{eq:dualL}--\eqref{eq:dualU} imply
\[
 d_H(\Id(p),\Id_m(Tp))\leq\max(K_L,K_U)\rho_T(p)\leq\max(K_L,K_U)\Delta,
\]
\[
 \operatorname{width}(\Id_m(Tp))-\operatorname{width}(\Id(p))
 \leq(K_L+K_U)\rho_T(p)\leq(K_L+K_U)\Delta.
\]
Here $d_H$ is the Hausdorff distance between compact intervals. The constants may depend on $p,g,n$ and the chosen dual solutions. Uniform rates for a family require uniformly bounded constants. Computing these certificates generally requires the original LP, so they are diagnostics and conditional theory, not a cheap surrogate-only stopping rule. Singleton bins contribute zero. A singleton original support has identically zero ATE and is handled separately.

\subsection{Why small outcome gaps need not
	produce sharp causal bounds}\label{app:counter}
For any $0<\varepsilon<1/2$, set $g=(0,\varepsilon/2,\varepsilon,1)$. The only nonzero observed cells are
\[
p_{\varepsilon/2,0,0}=1/2,\quad p_{1,1,0}=1/2,\quad
p_{0,0,1}=p_{\varepsilon,0,1}=1/4,\quad p_{1,1,1}=1/2.
\]
A feasible latent distribution assigns probability $1/2$ to
$(Y_0,Y_1,D_0,D_1)=(\varepsilon/2,1,0,1)$ and probabilities $1/4$ each to $(0,1,1,0)$ and $(\varepsilon,1,1,0)$. The untreated supports for $z=0$ and $z=1$ are disjoint, so there can be no never-takers. Because each instrument arm has untreated mass $1/2$, the two switching strata exhaust the population. There can be no always-takers either. Everyone's $Y_1$ is observed as one and $\mathbb EY_0=\varepsilon/2$. Hence $\Id(p)=\{1-\varepsilon/2\}$.

Use bins $\{0,\varepsilon/2,\varepsilon\}$ and $\{1\}$. There are three retained values and $\Delta=\varepsilon$. Compression makes both instrument arms identical: untreated mass $1/4$ at each of $0,\varepsilon$ and treated mass $1/2$ at one. For either arm, observed contributions imply $\mathbb EY_1\in[1/2,1]$ and $\mathbb EY_0\in[\varepsilon/4,\varepsilon/4+1/2]$, hence
\[
 \Id_m(Tp)=[-\varepsilon/4,1-\varepsilon/4].
\]
Both extrema are attainable: use never-takers of masses $1/4$ at each untreated value and always-takers of mass $1/2$ with $Y_1=1$; set the unobserved outcomes to zero/one as appropriate. The original interval has width zero; the compressed interval has width exactly one. Its Hausdorff error is $1-\varepsilon/4$. Thus there is no bound $f(\Delta)\to0$ uniform over all ordered supports and feasible laws, even for $n=4$, $m=3$, and outcome span one. In particular an unconditional $C\Delta$ statement with support-independent $C$ is false. This varying-support counterexample does not contradict eventual exactness on one fixed finite support.

\subsection{Anytime nested refinement and finite-support convergence}\label{app:anytime}
Let the retained original support indices be a knot set $S\subseteq\{0,\ldots,n-1\}$ containing $0$ and $n-1$. Between adjacent knots $a<b$, define $T_S$ by the unique barycentric interpolation from each $g_y$, $a\le y\le b$, to $g_a$ and $g_b$. If $S\subset S'$ and $S'$ is obtained by adding knots, apply the coarse rule $T_S$ to each fine retained value in $S'$ to obtain a stochastic matrix $R_{S\leftarrow S'}$. On every coarse interval, the two coarse barycentric coordinate functions are affine in the numerical outcome value. Taking their expectation under the fine barycentric representation therefore reproduces their value at the original point, giving the exact factorization
\[
T_S=R_{S\leftarrow S'}T_{S'},\qquad r_S^TR_{S\leftarrow S'}=r_{S'}^T.
\]
The second identity means the interlevel map is itself target preserving. Applying Theorem~\ref{th:finiteiv} to the fine surrogate as the ``original'' model yields
\[
\Id(p)\subseteq\Id_{S'}(T_{S'}p)\subseteq\Id_S(T_Sp).
\]
Induction proves Proposition~\ref{prop:anytime} for any chain $S_1\subset S_2\subset\cdots\subset S_L$. The rule used to select the next knot never enters this proof. On a fixed finite support, adding one previously unretained point at each stage reaches $S=\{0,\ldots,n-1\}$ after at most $n-2$ additions; then $T_S=I$ and the exact original problem is recovered. This is eventual finite-support exactness, not a support-uniform rate.

\paragraph{Proof of Proposition~\ref{prop:outercomposition}.}
For every level $\ell$, Proposition~\ref{prop:anytime} gives $\Id(p)\subseteq\Id_\ell(T_\ell p)$, while certification of the inner optimizer gives $\Id_\ell(T_\ell p)\subseteq\mathcal B_\ell$. Hence $\Id(p)\subseteq\mathcal B_\ell$ for every $\ell$. Intersecting sets that all contain $\Id(p)$ preserves that containment, and the recursive definition $\mathcal C_\ell=\mathcal C_{\ell-1}\cap\mathcal B_\ell$ makes $\mathcal C_\ell\subseteq\mathcal C_{\ell-1}$ immediate. If $\mathcal B_\ell=\Id_\ell(T_\ell p)$ at every level, nestedness implies $\bigcap_{j\le\ell}\mathcal B_j=\Id_\ell(T_\ell p)$. Even if the earlier bounds were loose, an exact final interval at $T_L=I$ equals $\Id(p)$ and is contained in every earlier enclosure. For disconnected sets apply this argument to the closed interval hull throughout. This argument requires no convergence rate and applies to any optimizer whose reported interval is certified to contain the exact compressed identified set. It therefore supplies a safe composition rule for representation-level refinement and optimization-level anytime methods.

The same nesting logic applies to the finite-sample robust construction. If the fine feasible observation lies in $[T_{S'}\ell,T_{S'}u]$, positivity of $R_{S\leftarrow S'}$ maps it into $[T_S\ell,T_Su]$, while the interlevel product lift preserves the target. Hence robust outer intervals also tighten monotonically under the same nested chain.

\paragraph{Adaptive allocation policies.}
The implementation considers four policy families; all return an unretained original support point and therefore preserve the theorem above.
\begin{enumerate}
\item \emph{Largest-diameter/geometric}: split the current knot interval with the largest numerical diameter near its midpoint.
\item \emph{Mass-weighted}: prioritize an interval by observed outcome mass times numerical diameter and split near its mass-weighted median.
\item \emph{Observable-displacement ($\rho$) guided}: choose the support point that maximally reduces the current probability-weighted expected barycentric displacement $\rho_T(\hat p)$. This is an allocation diagnostic, not a universal error certificate.
\item \emph{Compressed-dual sensitivity}: use endpoint dual multipliers from the current compressed equality LP to prioritize displaced observed mass in intervals with large estimated dual variation. These are surrogate duals used only as a heuristic; the conditional bound in Appendix~\ref{app:dual} is stated using optimal duals of the original problem and should not be conflated with this policy.
\end{enumerate}
For comparison, an independently recomputed knot set chosen approximately to minimize the maximum interval diameter is evaluated at each matched $M$. Each such point is individually certified, but because the sets are not constrained to be nested their sequence is not promised to tighten monotonically. No policy is claimed to possess a universal approximation-error rate; Theorem~\ref{th:negative} rules out such a claim without additional regularity.

\section{Finite-sample outer inference: complete argument}\label{app:finite}
Fix a confidence error level $\delta\in(0,1)$. For each instrument stratum $z$, condition on its sample size $N_z$. The cell count $C_{ydz}$ is marginally binomial with parameters $(N_z,p_{ydz})$, even though the full vector of cells is multinomial. Let $B=nJK$ be the number of observed cells, and for each cell let $[\ell_{ydz},u_{ydz}]$ be a two-sided Clopper--Pearson interval with total cellwise error probability $\delta/B$. Exact binomial coverage and the union bound imply
\[
\Pr\!\left(\ell_{ydz}\le p_{ydz}\le u_{ydz}\;\text{for all }y,d,z\mid (N_z)_z\right)\ge1-\delta.
\tag{A.5}
\]
Define
\[
\mathcal Q_N=\{q\ge0:\mathbf1^Tq=1,\;\ell\le Aq\le u\},
\qquad [L_N,U_N]=\{c^Tq:q\in\mathcal Q_N\}.
\]
On the event in (A.5), if $q$ belongs to the population feasible set $\{q:Aq=p\}$, then $q\in\mathcal Q_N$. Therefore the complete population identified set is contained in $[L_N,U_N]$.

For the compressed construction, apply the positive observation map cellwise. Since $T\ge0$, (A.5) implies
\[
T\ell\le Tp\le Tu.
\]
For every population-feasible latent law $q$, Theorem~\ref{th:finiteiv} constructs a compressed latent law $\bar q$ with observation $Tp$ and identical target. Thus $\bar q$ is feasible for the compressed robust LP with box $[T\ell,Tu]$, and the same original target value belongs to $[\bar L_N,\bar U_N]$. The probability statement follows from (A.5). No asymptotic approximation is used. The price is conservatism from cellwise exact intervals and the union bound.

This construction separates three quantities that should not be conflated: the population sharp identified set $\Id_\theta(p)$; the population compressed outer set $\Id_{\theta,m}(Tp)$; and the sample-robust outer confidence interval. The first two differ only through representation/sharpness. The third additionally reflects sampling uncertainty.

\subsection{Tighter inference through simultaneous
	confidence regions}
\label{app:confidence-pushforward}

Theorem~8 uses a confidence box for the observed
cell probabilities. A more general construction
allows any simultaneous confidence region
defined on the original observed-data space.

Let $\mathcal C_N$ be a random polytope of
possible original conditional observed laws,
with
\begin{equation}
	\label{eq:original-confidence-region}
	\Pr\{p\in\mathcal C_N\mid(N_z)_z\}
	\ge 1-\delta.
\end{equation}

Let $T$ be a column-stochastic,
mean-preserving outcome map satisfying
Theorem~1, and let $T_{\rm obs}$ apply
this map separately to every observed
treatment/instrument cell.

Write $\overline{\mathcal Q}$ for the
compressed admissible latent-model
simplex and $\bar A$ for its observation
operator. Define
\begin{equation}
	\label{eq:compressed-confidence-region}
	\overline{\mathcal I}_{N,T}
	=
	\left\{
	\bar\theta(\bar q):
	\begin{array}{l}
		\bar q\in\overline{\mathcal Q},\\
		v\in\mathcal C_N,\\
		\bar A\bar q=T_{\rm obs}v
	\end{array}
	\right\}.
\end{equation}

\paragraph{Proposition (Confidence-region
	pushforward).}
Under the conditions of Theorem~1,
\begin{equation}
	\label{eq:confidence-pushforward-coverage}
	\Pr\left\{
	\mathcal I_\theta(p)
	\subseteq
	\overline{\mathcal I}_{N,T}
	\mid(N_z)_z
	\right\}
	\ge 1-\delta.
\end{equation}

For a zero-size arm use all probabilities in the simplex and impose no empirical restrictions on that arm. If a robust program is infeasible, report incompatibility and abstain from a threshold decision. Under compatibility this cannot occur on the simultaneous coverage event in exact arithmetic.

The result applies when $T$ is selected
using the same sample, provided every
realized map satisfies the structural
conditions of Theorem~1.

When $\mathcal C_N$ is polyhedral,
the endpoints of
$\overline{\mathcal I}_{N,T}$
are solutions of linear programs.

For nested admissible maps satisfying
$T_\ell=R_\ell T_{\ell+1}$, the
compressed robust intervals are nested.
At the identity map, the construction
recovers the original-resolution
robust identified interval.

\emph{Proof.}
Consider the simultaneous coverage
event $E=\{p\in\mathcal C_N\}$.

For any original feasible latent law
$q$ satisfying $Aq=p$,
Theorem~1 constructs a compressed
latent law $\bar q$ such that
\[
\bar A\bar q=T_{\rm obs}p,
\qquad
\bar\theta(\bar q)=\theta(q).
\]
On $E$, choose $v=p$ in
\eqref{eq:compressed-confidence-region}.
Every original compatible target
value is then contained in the
compressed robust target set.

This argument holds for every
realized admissible map $T$ on
the same event $E$.
Consequently, data-dependent
selection of $T$ leaves the
simultaneous-coverage guarantee
unchanged.

If $\mathcal C_N$ is polyhedral,
the defining constraints are
linear in $(\bar q,v)$ and the
target is affine, giving LP
endpoint problems.

For nested maps, apply the
interlevel product lift to
a fine-level compressed latent
law while keeping its witness
$v$ fixed. The target and
observation identities imply
the asserted interval nesting.

At $T=I$, the construction is
the original-resolution robust
IV problem.
\hfill$\square$

\paragraph{Simultaneous cumulative-probability
	confidence regions.}
The Dvoretzky--Kiefer--Wolfowitz (DKW)
inequality bounds the largest difference
between an empirical cumulative distribution
and its population counterpart.
For finite categorical outcomes, a fixed
ordering of the observed categories lets
us apply this bound to their cumulative
probabilities. We use these simultaneous
bounds to construct a confidence region
for the original observed IV law.
Within each instrument stratum $z$,
fix an ordering of the $nJ$
observable categories $(d,y)$
before inspecting the observations.

Let $\widehat F_{z,k}$
denote the empirical cumulative
probability through category $k$.
For a stratum with $N_z\ge1$, set
\[
\epsilon_z
=
\sqrt{
	\frac{\log(2K/\delta)}
	{2N_z}
}.
\]

The DKW confidence region is
\begin{equation}
	\label{eq:dkw-confidence-polytope}
	\mathcal C_N^{\rm DKW}
	=
	\left\{
	v:
	\begin{array}{l}
		v_z\in\Delta_{nJ},\\
		\left|
		\sum_{j\le k}v_{z,j}
		-\widehat F_{z,k}
		\right|
		\le\epsilon_z,\\
		\hfill\forall z,k
	\end{array}
	\right\}.
\end{equation}

For an empty instrument stratum,
its confidence component is
the full probability simplex.

The Dvoretzky--Kiefer--Wolfowitz inequality
\citep{massart1990tight}, combined with
a union bound over the $K$ instrument strata,
gives
\[
\Pr\{p\in\mathcal C_N^{\rm DKW}
\mid(N_z)_z\}\ge1-\delta.
\]

Therefore, the confidence-region
pushforward proposition applies
directly to this DKW polytope.

The auxiliary vector $v$ has
$nJK$ original observed-cell
coordinates. The compressed
latent response-type component
uses only $m^J|\mathcal R|$
variables.

\paragraph{Hybrid confidence region.}
We also consider
\[
\mathcal C_N^{\rm hybrid}
=
\mathcal C_N^{\rm CP}(\delta/2)
\cap
\mathcal C_N^{\rm DKW}(\delta/2).
\]
The union bound establishes
simultaneous coverage at least
$1-\delta$ for the intersection.

\paragraph{Expected-width comparison.}
We compare the procedures at
the original outcome resolution
on 24 synthetic finite-IV
populations with $n=16$.
Each sample size uses 50
independent sampling repetitions
per population, for 1,200
intervals per method.

\begin{table}[t]
	\centering
	\small
	\caption{Mean 95\% robust ATE
		interval width. The last column
		gives the paired DKW-minus-CP
		mean difference and its
		Monte Carlo 95\% half-width.}
	\label{tab:dkw-width-comparison}
	\begin{tabular}{rcccc}
		\hline
		$N$ & CP & DKW & Hybrid
		& DKW$-$CP \\
		\hline
		500
		& 1.0881 & 0.6154 & 0.6190
		& $-0.4727\pm0.0053$\\
		1000
		& 0.8723 & 0.5139 & 0.5119
		& $-0.3584\pm0.0035$\\
		5000
		& 0.5120 & 0.3700 & 0.3631
		& $-0.1421\pm0.0017$\\
		\hline
	\end{tabular}
\end{table}

All three procedures attained
empirical coverage $1.000$
on these simulation runs.
The simultaneous-coverage
theorems establish the
nominal 95\% guarantee;
the reported widths quantify
the Monte Carlo performance
on the fixed tested population
collection.

\paragraph{Compressed DKW inference.}
The confidence polytope is built
on the original observed cells,
and the outcome map acts on its
possible probability vectors.

In a separate compressed-DKW
experiment at $N=500$, the
mean original-resolution DKW
interval width is $0.6128$.
At retained support $M=8$,
the $\rho$-guided compressed
interval has mean width $0.6134$.

At $N=1000$, the corresponding
widths are $0.5105$ and
$0.5109$.

The original confidence event
certifies the population target
at every selected compression
level. Refinement knots may
therefore be chosen using
observed frequencies.

\paragraph{Corollary (Finite-sample
	threshold decisions).}
Let $C_{N,\ell}$ be a certified
outer interval containing the
compressed robust target set
at refinement level $\ell$.

For a threshold $\tau$,
declare a conclusion only when
\[
\inf C_{N,\ell}>\tau
\quad\text{or}\quad
\sup C_{N,\ell}<\tau.
\]

Under the simultaneous-confidence
condition above, the probability
of any incorrect conclusion
during data-dependent refinement
is at most $\delta$.

\emph{Proof.}
On $E=\{p\in\mathcal C_N\}$,
the confidence-region proposition
gives
\[
\mathcal I_\theta(p)
\subseteq C_{N,\ell}
\]
for every admissible selected
refinement level.

Thus every declared threshold
conclusion holds for every
original population-compatible
target value on the same event.
Any incorrect declaration
implies $E^c$, whose probability
is at most $\delta$.
\hfill$\square$

\section{Algorithms and implementation details}\label{app:algorithms}
\subsection{Barycentric endpoint map}
Partition the ordered support into contiguous bins. For each nonsingleton bin with retained numerical endpoints $l<h$, an original value $g_y\in[l,h]$ is mapped to $l$ and $h$ with Eq.~\eqref{eq:bary}. A singleton maps to itself. Each column of $T$ has at most two nonzeros, is stochastic, and satisfies $r^TT=g^T$ up to floating-point roundoff. The population observed law is compressed by applying $T$ separately to the outcome coordinate for every treatment and instrument cell.

The implementation checks expectation preservation with a scale-aware floating-point tolerance
\[
\max\{2\times10^{-12},\;64\,\epsilon_{\rm mach}\max(1,\|g\|_\infty)\},
\]
where $\epsilon_{\rm mach}$ denotes machine epsilon. This scale-aware tolerance is needed when numerical outcomes are measured in large physical units such as dollars. This arithmetic check is separate from the LP feasibility/certificate tolerance.

\subsection{LP certification}
Population validation and finite-sample experiments use SciPy/HiGHS with requested primal and dual feasibility tolerances $10^{-9}$. Returned endpoint solutions are independently checked for primal feasibility, dual feasibility, and duality gap, with a common acceptance threshold $2\times10^{-8}$. The clean timing study additionally evaluates multiple exact backends and selects the fastest backend that passes the same certification gate for each paired case/repetition. Gurobi is restricted to one solver thread.

\paragraph{Numerical decision checks.}
The mathematical decision certificate applies to
valid outer enclosures of the exact surrogate LP
optima. In the reported floating-point experiments,
we independently check primal feasibility, dual
feasibility, and duality gaps against a tolerance
of $2\times10^{-8}$. A sign is declared only when
the relevant computed endpoint is separated from
zero by more than $10^{-6}$.

These checks provide a documented numerical
acceptance criterion. Fully directed-rounding
interval certificates can be used when
machine-verified endpoint enclosure is required.
\subsection{Anytime/adaptive refinement results}\label{app:anytime-exp}
\begin{figure}[htbp]
\centering
\includegraphics[width=.84\linewidth]{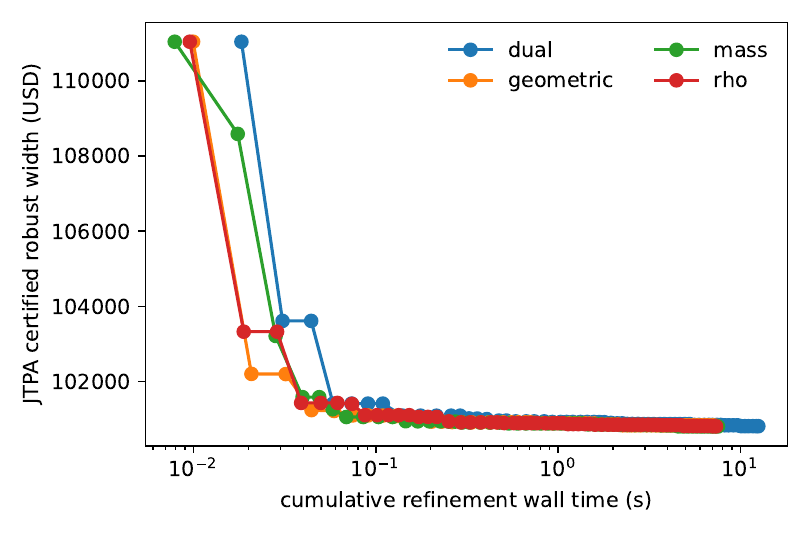}
\caption{JTPA nested refinement. Every displayed policy is a certified nested chain; the exact robust interval width is the limiting reference. Cumulative time includes all preceding refinement levels and therefore should not be compared to a one-shot solve as a speedup.}
\label{fig:anytime-jtpa}
\end{figure}

We evaluate the four nested policies from Appendix~\ref{app:anytime} on 36 nonadversarial randomly generated binary-IV populations (24 with $n=128$, 12 with $n=256$), 24 adversarial $(K,J,n)=(3,2,48)$ populations, and JTPA. The resulting 244 nested policy trajectories contain 7,692 certified states and 7,448 interlevel transitions. Every nested trajectory is numerically monotone. Independently optimized partitions are a separate comparison. They need not factor through one another and their intervals can widen between budgets. Across all states, the largest primal residual is $6.87\times10^{-10}$, dual residual $1.53\times10^{-11}$, duality gap $8.01\times10^{-11}$, and interlevel factorization error $3.33\times10^{-16}$. These diagnostics are comfortably inside the common $2\times10^{-8}$ acceptance threshold; Table~\ref{tab:anytime-full} reports the sharpness results and Figure~\ref{fig:anytime-jtpa} shows the JTPA refinement trajectory.

\begin{table}[htbp]
\centering\scriptsize
\caption{Nested-policy and independent-partition sharpness at selected retained support sizes. Generated directly from the raw per-instance trajectories. Independent minimax partitions are individually certified but not constrained to be nested.}
\label{tab:anytime-full}
\resizebox{\linewidth}{!}{
\begin{tabular}{llrrrr}
\toprule
family & policy & $M$ & cases & median infl. & p90 infl.\\
\midrule
adversarial k3 & dual & 8 & 24 & 20.50\% & 28.40\% \\
adversarial k3 & dual & 16 & 24 & 14.34\% & 19.43\% \\
adversarial k3 & dual & 32 & 24 & 6.06\% & 8.54\% \\
adversarial k3 & geometric & 8 & 24 & 19.86\% & 28.29\% \\
adversarial k3 & geometric & 16 & 24 & 15.66\% & 20.42\% \\
adversarial k3 & geometric & 32 & 24 & 7.04\% & 9.37\% \\
adversarial k3 & independent minimax & 8 & 24 & 20.29\% & 27.29\% \\
adversarial k3 & independent minimax & 16 & 24 & 16.15\% & 19.65\% \\
adversarial k3 & independent minimax & 32 & 24 & 7.45\% & 10.13\% \\
adversarial k3 & mass & 8 & 24 & 19.64\% & 27.32\% \\
adversarial k3 & mass & 16 & 24 & 15.26\% & 18.39\% \\
adversarial k3 & mass & 32 & 24 & 6.14\% & 8.60\% \\
adversarial k3 & rho & 8 & 24 & 20.02\% & 26.25\% \\
adversarial k3 & rho & 16 & 24 & 15.16\% & 18.42\% \\
adversarial k3 & rho & 32 & 24 & 5.90\% & 8.23\% \\
ordinary binary & dual & 8 & 36 & 2.89\% & 5.15\% \\
ordinary binary & dual & 16 & 36 & 2.54\% & 4.54\% \\
ordinary binary & dual & 32 & 36 & 1.99\% & 3.48\% \\
ordinary binary & geometric & 8 & 36 & 2.95\% & 5.10\% \\
ordinary binary & geometric & 16 & 36 & 2.57\% & 4.60\% \\
ordinary binary & geometric & 32 & 36 & 2.13\% & 3.90\% \\
ordinary binary & independent minimax & 8 & 36 & 2.90\% & 5.10\% \\
ordinary binary & independent minimax & 16 & 36 & 2.64\% & 4.66\% \\
ordinary binary & independent minimax & 32 & 36 & 2.04\% & 3.96\% \\
ordinary binary & mass & 8 & 36 & 2.93\% & 5.17\% \\
ordinary binary & mass & 16 & 36 & 2.60\% & 4.55\% \\
ordinary binary & mass & 32 & 36 & 2.04\% & 3.73\% \\
ordinary binary & rho & 8 & 36 & 2.95\% & 5.18\% \\
ordinary binary & rho & 16 & 36 & 2.50\% & 4.57\% \\
ordinary binary & rho & 32 & 36 & 2.04\% & 3.74\% \\
\bottomrule
\end{tabular}}
\end{table}

The nonadversarial-family gains from adaptivity are intentionally modest. At $M=32$, median relative inflation is 2.13\% for geometric refinement, 1.99\% for dual-guided refinement, and 2.04\% for $\rho$-guided refinement. The hard family separates the policies more clearly: geometric refinement gives 7.04\% median / 9.37\% p90 inflation, dual-guided 6.06\% / 8.54\%, and $\rho$-guided 5.90\% / 8.23\%. No policy is claimed to dominate instancewise or asymptotically.

\subsection{Multivalued-IV clean timing}\label{app:nonbinary}
The multivalued-IV benchmark has two phases. A broad case-parallel phase validates all requested settings, while timing claims use a separate serial fresh-process phase with one BLAS/solver thread and no concurrent case. Clean timing uses three cases and three repetitions for each setting, yielding nine paired measurements per retained support size. Every one of the 108 clean jobs passes certification; the largest primal residual is $2.78\times10^{-16}$, dual residual $9.99\times10^{-16}$, and duality gap $6.67\times10^{-16}$. Table~\ref{tab:nonbinary-full} reports the complete sweep.

\begin{table}[htbp]
\centering\small
\caption{Complete multivalued-IV clean timing sweep. Variable reduction follows exactly from $(n/m)^J$.}
\label{tab:nonbinary-full}

\begin{tabular}{lrrrr}
\toprule
setting & $M$ & pairs & median speedup & median infl.\\
\midrule
$(3,2,48)$ & 8 & 9 & 12.8$\times$ & 4.36\% \\
$(3,2,48)$ & 16 & 9 & 7.7$\times$ & 3.30\% \\
$(3,2,48)$ & 24 & 9 & 3.3$\times$ & 2.35\% \\
$(3,3,12)$ & 6 & 9 & 8.0$\times$ & 0.47\% \\
$(3,3,12)$ & 8 & 9 & 3.6$\times$ & 0.35\% \\
$(3,3,12)$ & 10 & 9 & 2.6$\times$ & 0.20\% \\
$(4,2,40)$ & 8 & 9 & 18.7$\times$ & 4.08\% \\
$(4,2,40)$ & 16 & 9 & 6.7$\times$ & 2.94\% \\
$(4,2,40)$ & 24 & 9 & 2.9$\times$ & 2.16\% \\
\bottomrule
\end{tabular}
\end{table}

The strongest representative settings are $(K,J,n,M)=(3,2,48,8)$ with 36$\times$ fewer latent variables, 12.8$\times$ median wall-time speedup and 4.36\% median inflation; $(4,2,40,8)$ with 25$\times$ fewer variables, 18.7$\times$ speedup and 4.08\% inflation; and $(3,3,12,6)$ with 8$\times$ fewer variables, 8.0$\times$ speedup and 0.47\% inflation. This supports the computational consequence of the finite-$J,K$ theorem beyond binary IV without claiming that speedup is determined by variable count alone.

\subsection{Certified causal decisions:
	hard-family evaluation}
\label{app:decision-benchmark}

\paragraph{Experimental question.}
The decision benchmark measures
how much retained outcome resolution
is needed to certify the sign of
the original sharp ATE.

The population-level stopping rule
is Eq.~\eqref{eq:original-threshold-decision}
with $\tau=0$.

\paragraph{Hard-family construction.}
The family is constructed by
perturbing the finite-support
sharpness counterexample of
Theorem~5.

For $n=48$, the evaluation
contains 80 cases from a fixed
grid of outcome locations,
contamination levels, noise
seeds, and sign-mirrored
outcome transformations.

The $n=96$ extension contains
150 cases, of which 144 have
original sharp intervals
excluding zero.

The population designs are
deliberately challenging.
Mirrored outcomes and shared
perturbation seeds introduce
dependence between design
conditions.

\paragraph{Certification outcome.}
The exact original LP determines
whether a case has an identifiable
ATE sign. Each compressed method
receives the original observed
law and determines whether its
own certified outer interval
excludes zero.

The exact original target
endpoints are used to evaluate
certification success, rather
than to select refinement knots
or trigger stopping.

\begin{table}[t]
	\centering
	\small
	\caption{Hard-family sign certificates
		at matched retained support sizes.}
	\label{tab:hard-family-full}
	\begin{tabular}{ccrrr}
		\hline
		$n$ & $M$ & Geometric
		& Mass & $\rho$\\
		\hline
		48 & 8  & 12/80 & 72/80 & 80/80\\
		48 & 16 & 16/80 & 80/80 & 80/80\\
		96 & 8  & 6/144 & 122/144 & 114/144\\
		96 & 16 & 9/144 & 144/144 & 144/144\\
		\hline
	\end{tabular}
\end{table}

\paragraph{Matched time to decision.}
The timing study uses the same
80 predefined $n=48$ cases
with three repetitions per case.
Each method runs in a separate
fresh process, with one solver
and BLAS thread and no concurrent
timing jobs.

Exact references include certified
HiGHS full-primal, reduced-primal,
and reduced-dual formulations.
Two sign-first variants solve
one original endpoint first and
solve the other endpoint only
when needed.

For each paired case and
repetition, the exact comparison
uses the fastest successfully
certified original sign-first
procedure. Gurobi is excluded
from this decision-timing study.

Compressed computation includes
knot selection, construction
of the stochastic map,
transformation of observed
probabilities, surrogate LP
construction, certified endpoint
optimization, and all refinement
steps up to the first sign
certificate.

Input fixtures are prepared
before timing. The timed region
begins after fixture loading and
excludes Python process startup.

\begin{table}[t]
	\centering
	\small
	\caption{Decision timing at $n=48$
		with maximum support $M=16$.
		Median ratios are conditioned on
		successful compressed certificates.}
	\label{tab:hard-decision-timing}
	\begin{tabular}{lccc}
		\hline
		Policy & Success & Median (s)
		& Exact/comp.\\
		\hline
		Geometric & 48/240 & 0.0271 & 2.600\\
		Mass & 240/240 & 0.0183 & 3.199\\
		$\rho$ & 240/240 & 0.0265 & 2.706\\
		\hline
	\end{tabular}
\end{table}

The 240 runs comprise repeated
measurements on 80 underlying
population designs.
Methods that do not certify
a sign by the support ceiling
report an abstention.

Each reported speed ratio is
the median of paired
exact-baseline/compressed
algorithmic runtimes over
successful compressed runs.

\subsection{Matched nonlinear causal-bound experiments}
\label{app:nonlinear-exp}

We evaluate the nonlinear preservation
result of Appendix~\ref{app:nonlinear-moments}
on the binary-instrument, binary-treatment
finite-IV response-type model with
all four treatment-response patterns.

Two tasks are considered:
(i) bounding the cross-world covariance
$\operatorname{Cov}(Y_0,Y_1)$;
(ii) bounding the ATE subject to
$\operatorname{Cov}(Y_0,Y_1)=0$.

Both involve nonlinear optimization
in latent-model probabilities.
The second task also has a
nonconvex feasible-model restriction.

\paragraph{Spatial outer relaxations.}
Let
\[
x=\E[Y_0],\quad y=\E[Y_1],
\quad z=\E[Y_0Y_1],\quad w=xy.
\]
On any rectangle
$x\in[\ell_x,u_x]$,
$y\in[\ell_y,u_y]$,
the McCormick inequalities are
\begin{align*}
	w&\ge \ell_xy+\ell_yx-\ell_x\ell_y,\\
	w&\ge u_xy+u_yx-u_xu_y,\\
	w&\le u_xy+\ell_yx-u_x\ell_y,\\
	w&\le \ell_xy+u_yx-\ell_xu_y.
\end{align*}
The covariance target is $z-w$.
For the zero-covariance restriction,
the relaxed problem imposes $z=w$
and optimizes the ATE.

An exhaustive partition of the
moment ranges and the corresponding
outer relaxations provide globally
valid mathematical bounds.
The computations use floating-point
solver tolerances; directed-rounding
LP certificates are not claimed.

\paragraph{Direct SCIP and HiGHS comparisons.}
The original and compressed
representations use identical
generated populations and matched
optimization configurations within
each solver family.

Direct SCIP/PySCIPOpt uses scalar
auxiliary moment variables and a
bilinear nonlinear constraint.
The working configuration disables
SCIP heuristics identically on
both representations.

The separate HiGHS comparison uses
16 spatial McCormick LP boxes
with the same partition depth at
original and compressed resolution.

\begin{table}[t]
	\centering
	\small
	\caption{Matched nonlinear comparisons.
		Ratios are medians of paired runtimes.
		For covariance, both representations
		certify the illustrative threshold
		$\tau=0.135$ in all six $n=64$ cases.
		}
	\label{tab:nonlinear-matched}
	\begin{tabular}{llrrr}
		\toprule
		Problem & Solver & $n$ & Cases
		& Median ratio\\
		\midrule
		Covariance & SCIP & 64 & 6
		& $1.52\times$\\
		Covariance & HiGHS LP & 64 & 6
		& $70.77\times$\\

		\bottomrule
	\end{tabular}
\end{table}

For the six $n=64$ covariance
instances, median original and
compressed SCIP elapsed times
are $25.80$ and $12.45$ seconds.
The corresponding HiGHS
in-process times are $6.36$
and $0.0896$ seconds.

SCIP reports solver global dual
upper bounds with statuses
\texttt{optimal} or
\texttt{gaplimit}. For the same
six instances, the median
compressed-minus-original upper
bound difference is approximately
$0.00157$ for SCIP.

At threshold $\tau=0.132$,
original SCIP certifies 6/6
instances and compressed SCIP
certifies 5/6. This illustrates
the potential loss of decision
sharpness under compression.

\begin{figure}[t]
	\centering
	\includegraphics[width=\linewidth]
	{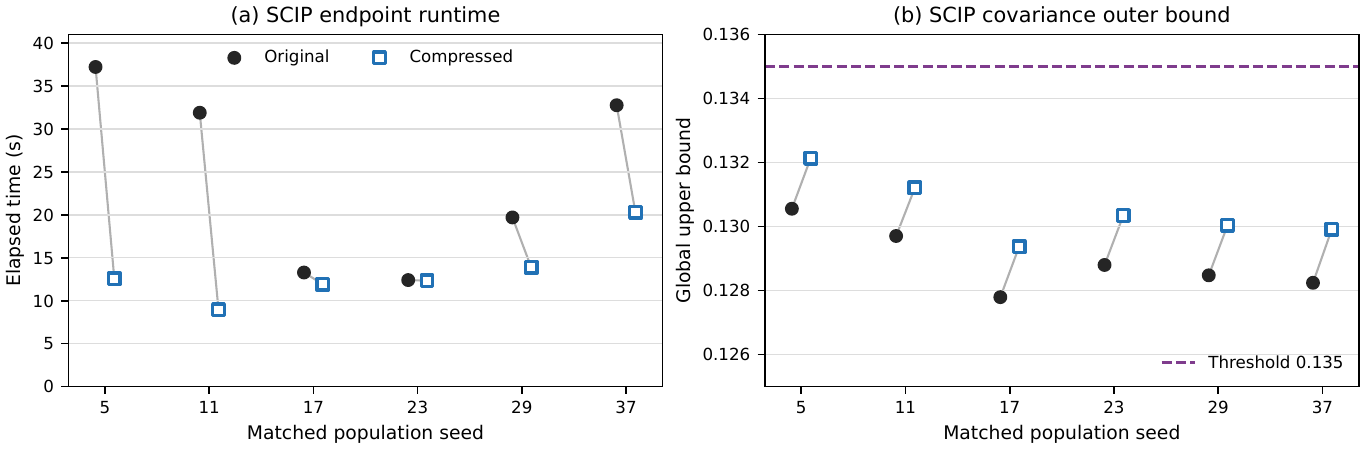}
	\caption{Matched original (filled circles)
		and compressed (open squares) SCIP
		covariance experiments at $n=64,M=8$
		over six population seeds.
		Left: separate-subprocess elapsed
		time including startup, measured
		at solver termination
		(\texttt{optimal} or \texttt{gaplimit}),
		not time to the first threshold certificate.
		Right: solver-reported global upper
		bounds; the dashed line is the exploratory
		threshold $\tau=0.135$.
		Both representations establish this
		threshold in all six cases, while the
		compressed upper bound is larger
		in every case.}
	\label{fig:nonlinear-scip-paired}
\end{figure}

\paragraph{Larger-support pilot.}
At $n=128,M=8$, one exploratory
covariance-target case contains
65,536 original latent variables
versus 256 compressed variables.

Under a 60-second SCIP solver
limit per endpoint, original
SCIP reports global upper
bound $0.140553$ with status
\texttt{timelimit}. Compressed
SCIP reports upper bound
$0.129312$ with status
\texttt{gaplimit}.

At the illustrative threshold
$\tau=0.135$, compressed SCIP
therefore establishes the
conclusion within the budget,
whereas the original SCIP
upper bound remains inconclusive.

The separate-subprocess elapsed
times, including Python startup,
are $75.61$ and $8.89$ seconds.

A matched HiGHS spatial-LP
comparison on the same population
produces original and compressed
upper bounds $0.130074$ and
$0.131643$, respectively,
in $54.25$ and $0.0936$
in-process seconds.
Both establish the threshold.

Thus the original-resolution
problem is not inherently
unsolvable; the SCIP result
demonstrates a fixed-budget
advantage for the tested
solver configuration.

\paragraph{Interpretation and scope.}
The threshold was selected
during exploratory development.
The populations are constructed
synthetic cases, and the results
do not establish a universal
runtime advantage.

SCIP and HiGHS timings use
different execution protocols
and are not combined into
a cross-solver speedup statistic.

The mathematical outer validity
follows from the moment-preserving
lift and the corresponding
optimization relaxations.
The reported numerical bounds
use floating-point solvers
rather than formal directed-rounding
interval certificates.

The published AutoBounds
implementation is not benchmarked
in these experiments
\citep{duarte2024}.
Full code, paired outputs,
solver statuses, gaps, and
execution settings are provided
in the companion code package.

\subsection{Direct analytical-representation scaling}\label{app:analytical-barrier}
\begin{figure}[htbp]
\centering
\includegraphics[width=.68\linewidth]{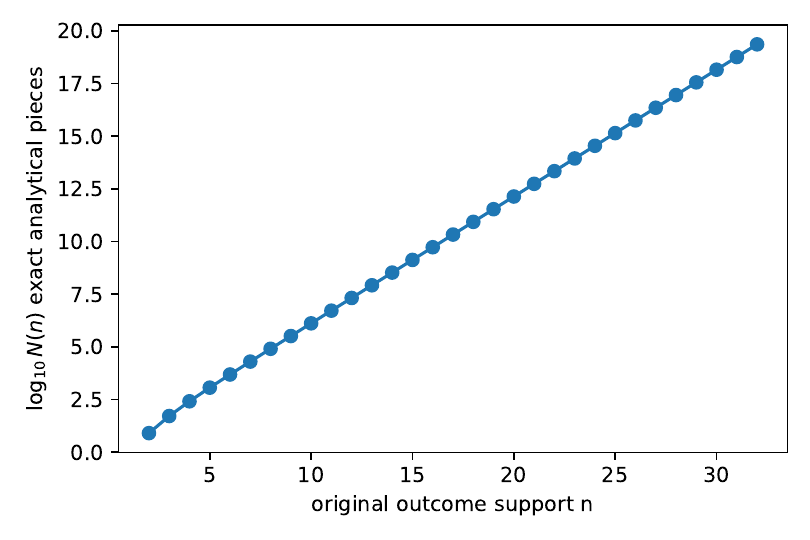}
\caption{Exact analytical piece count $N(n)$ from Eq.~\eqref{eq:termcount}. The plotted values are formula-exact; the construction itself is explicitly materialized and count-checked through $n=8$.}
\label{fig:analytical-barrier}
\end{figure}

The archived exact analytical construction is materialized for $n=2,\ldots,8$. Its piece count agrees exactly with Eq.~\eqref{eq:termcount} at every size: $8,52,260,1156,4868,19972,80900$. On the test server, construction time rises from $3.0\times10^{-4}$ s at $n=2$ to 2.78 s at $n=8$, while peak RSS reaches 199 MB. Formula evaluation gives $N(16)=5{,}368{,}446{,}980$ and $N(32)=23{,}058{,}430{,}074{,}957{,}070{,}340$. A fixed $m=8$ surrogate remains at 80,900 pieces regardless of original $n$. Figure~\ref{fig:analytical-barrier} visualizes this growth. These measurements illustrate output-size growth of the exact analytical representation; they are not extrapolated into a lower bound on pointwise LP runtime.

\subsection{Certified optimization and AutoBounds}
\label{app:autobounds}

Proposition~\ref{prop:outercomposition}
is optimizer-independent: an outer
bound on the compressed target set
is automatically an outer bound
on the original target set.

The public AutoBounds implementation
of \citet{duarte2024} was also
investigated. In the tested
environment, its multiprocessing
SCIP-worker interface failed before
optimization because PySCIPOpt
model objects could not be serialized
under the active worker-launch
configuration. We therefore report
no AutoBounds performance comparison.

The direct SCIP/PySCIPOpt experiments
in Appendix~\ref{app:nonlinear-exp}
use a separately constructed
finite-IV polynomial model.
Their successful execution does
not constitute a benchmark of
the AutoBounds front-end.

\subsection{Reproducibility of the experiments}\label{app:v7-repro}
Each independent job records its deterministic seed, experimental configuration, solver status, objective values, certification diagnostics, problem dimensions, timing, and software metadata. Rerunning skips matching successful jobs. A separate aggregation program rejects containment or monotonicity violations, reports missing or unsupported external-method runs, and generates CSV, JSON, TeX tables, and figures directly from raw files.

\section{Population validation and sharpness details}\label{app:population-exp}
\subsection{Binary validation}
\begin{figure}[htbp]
\centering
\includegraphics[width=.78\linewidth]{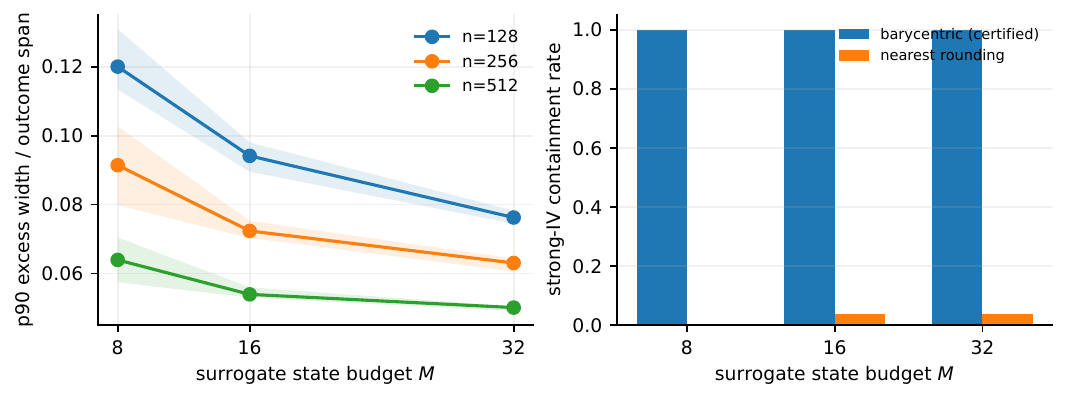}
\caption{Binary-IV population validation. Barycentric compression preserves outer validity across the validation grid, while nearest deterministic rounding fails on most strong-instrument cases.}
\label{fig:binary-app}
\end{figure}

For binary $Z,D$, support sizes $n\in\{128,256,512\}$ and retained budgets $M\in\{8,16,32\}$ are evaluated over 90 ordinary and 18 strong-instrument cases per support size. Barycentric containment holds in 972/972 cells, with target and observed-mean distortions at numerical precision. A nearest-endpoint rule, which does not preserve outcome means, contains only 4/162 strong-instrument intervals. At $n=512$, nonadversarial-family p90 normalized excess widths are 0.0639, 0.0539, and 0.0501 for $M=8,16,32$; Figure~\ref{fig:binary-app} summarizes the validity comparison.

\subsection{Validation with multiple instrument and treatment levels}
Each case samples a feasible latent population, constructs its observed law, solves the original LP, forms the explicit product-lifted latent law, solves the compressed LP, and checks observation commutation, each potential-outcome mean, the affine target, the complete treatment-response marginal, interval containment, and solver diagnostics. Table~\ref{tab:general-app} reports the complete results.

\begin{table}[htbp]
\centering\small
\caption{Detailed generalized population validation.}
\label{tab:general-app}
\begin{tabular}{lrrrrrr}
\toprule
Configuration & cases & cells & coverage & median & p90 & max\\
\midrule
$K=3,J=2,n=48$, random & 600 & 2400 & 2400/2400 & 2.73\% & 6.01\% & 13.86\%\\
$K=4,J=2,n=40$, random & 600 & 2400 & 2400/2400 & 2.21\% & 5.34\% & 11.82\%\\
$K=3,J=3,n=12$, random & 240 & 960 & 960/960 & 0.33\% & 0.75\% & 1.84\%\\
$K=3,J=3,n=16$, monotone & 300 & 900 & 900/900 & 0.00\% & $<10^{-12}$ & 0.29\%\\
$K=3,J=2,n=48$, adversarial & 1000 & 7000 & 7000/7000 & 17.39\% & 26.89\% & 63.65\%\\
\bottomrule
\end{tabular}
\end{table}

The adversarial suite uses budgets $M\in\{4,6,8,12,16,24,32\}$. Its median relative width inflations are 24.60\%, 22.41\%, 20.53\%, 17.87\%, 15.18\%, 11.03\%, and 7.56\%, respectively; p90 values are 33.37\%, 29.80\%, 27.19\%, 23.58\%, 20.02\%, 14.90\%, and 10.72\%. The worst observed $M=32$ case remains 20.48\% wider than the exact original interval. The purpose of this suite is to quantify conservatism, not to search only for favorable instances.

\section{Contention-free timing protocol and complete summary}\label{app:timing}
Fixtures are generated before measurement. No cases execute concurrently. Each $(\text{case},\text{backend},\text{repeat})$ executes in a fresh Python subprocess. OpenMP, OpenBLAS, MKL, NumExpr, and the LP solver are restricted to one thread. For each case/repetition, the oracle exact time is the smallest successfully certified time among: a full sparse HiGHS primal formulation, a reduced sparse HiGHS primal dual-simplex formulation, a reduced exact dual dual-simplex formulation, and a Gurobi reduced primal using one-thread dual-simplex reoptimization. The grid uses $n\in\{128,256,512\}$, trials $\{0,4,8,90,93,96\}$, budgets $M\in\{8,16,32,64\}$, and five repetitions, yielding 30 paired speedups per $(n,M)$. Across the 90 exact case/repetition reference selections, the chosen backends are reduced HiGHS dual (45), Gurobi (26), reduced HiGHS primal (15), and full HiGHS primal (4). Table~\ref{tab:timing-app} reports the complete timing grid.

\begin{table}[htbp]
\centering\small
\caption{Complete clean timing summary. IQR is the 25th--75th percentile of paired speedups.}
\label{tab:timing-app}
\begin{tabular}{rrrrr}
\toprule
$n$ & $M$ & median speedup & IQR & median compressed time (s)\\
\midrule
128 & 8 & 38.76 & 33.02--46.58 & 0.0160\\
128 & 16 & 28.90 & 24.55--38.47 & 0.0221\\
128 & 32 & 12.94 & 11.97--14.72 & 0.0512\\
128 & 64 & 4.28 & 4.05--5.36 & 0.1484\\
256 & 8 & 199.27 & 179.09--218.06 & 0.0178\\
256 & 16 & 152.63 & 140.09--179.58 & 0.0236\\
256 & 32 & 70.99 & 65.73--80.19 & 0.0529\\
256 & 64 & 25.13 & 22.44--27.19 & 0.1523\\
512 & 8 & 576.67 & 472.36--1239.69 & 0.0223\\
512 & 16 & 482.31 & 398.29--1141.73 & 0.0275\\
512 & 32 & 236.17 & 201.31--570.74 & 0.0552\\
512 & 64 & 88.11 & 74.53--194.26 & 0.1484\\
\bottomrule
\end{tabular}
\end{table}

\subsection{Large-support scaling}
\begin{figure}[htbp]
\centering
\includegraphics[width=.72\linewidth]{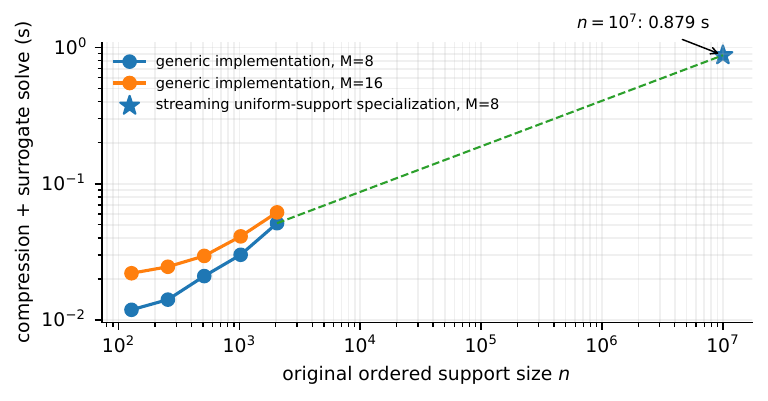}
\caption{Fixed-resolution scaling. The largest point is a streaming implementation of the same barycentric map on uniform support and is not used as an empirical speedup against an unrun exact solve.}
\label{fig:scale-app}
\end{figure}

A fixed-resolution implementation is evaluated through $n=2048$. For $n=10^7,M=8$, a streaming specialization for uniform support takes 0.863 s for compression and 0.016 s for the certified surrogate LP, 0.879 s total, with 759 MB peak RSS. Analytical enumeration over the 80,900 surrogate vertices agrees with the LP to $1.11\times10^{-16}$. The original binary latent LP would contain $4\times10^{14}$ variables. This experiment demonstrates surrogate scalability only; no exact original solve is performed at $n=10^7$. Figure~\ref{fig:scale-app} summarizes the fixed-resolution scaling.

\section{Finite-sample experiment details}\label{app:finite-exp}
The finite-sample study uses $K=3,J=2,n=16$, 12 independently generated feasible population laws, 100 repeated samples from each law, and total sample sizes $N\in\{500,1000,5000\}$. Instrument strata are sampled according to the experiment generator and the robust LP conditions on the resulting stratum sizes. Every sample produces three intervals: uncompressed, compressed at $M=8$, and compressed at $M=16$. Thus there are 3,600 independent sampling tasks and 10,800 reported intervals; Table~\ref{tab:finite-app} reports coverage and conservatism.

\begin{table}[htbp]
\centering\small
\caption{Finite-sample coverage and conservatism. Width ratio is interval width divided by the population identified-set width.}
\label{tab:finite-app}
\begin{tabular}{rrlrrrr}
\toprule
$N$ & $M$ & method & runs & coverage & median ratio & p90 ratio\\
\midrule
500 & -- & original & 1200 & 1.000 & 1.883 & 1.970\\
500 & 8 & compressed & 1200 & 1.000 & 1.944 & 2.031\\
500 & 16 & compressed & 1200 & 1.000 & 1.906 & 1.993\\
1000 & -- & original & 1200 & 1.000 & 1.699 & 1.779\\
1000 & 8 & compressed & 1200 & 1.000 & 1.750 & 1.827\\
1000 & 16 & compressed & 1200 & 1.000 & 1.725 & 1.803\\
5000 & -- & original & 1200 & 1.000 & 1.384 & 1.433\\
5000 & 8 & compressed & 1200 & 1.000 & 1.418 & 1.479\\
5000 & 16 & compressed & 1200 & 1.000 & 1.402 & 1.459\\
\bottomrule
\end{tabular}
\end{table}
All endpoint solutions satisfy primal, dual, and gap checks below $9\times10^{-16}$ in this experiment. The observed 100\% coverage is compatible with, but stronger than, the nominal lower guarantee because the simultaneous construction is conservative.

\section{JTPA empirical benchmark}\label{app:jtpa}
The public JTPA dataset is distributed by the Mathematical Research Data Initiative and Sukjin Han under CC BY-NC 4.0 \citep{jtpa2026}. We use \texttt{Z2} as randomized assignment, \texttt{D2} as actual training receipt, and \texttt{earnings} as 30-month earnings, consistent with the documented variables and the established JTPA IV application \citep{abadie2002}. After removing rows missing the required variables, 9,223 observations remain: 3,090 with $Z=0$ and 6,133 with $Z=1$. The observed training-receipt difference between assignment arms is 0.6407.

Before applying the certified stochastic compression, we deterministically define the finite-support empirical estimand used in this benchmark. Earnings are sorted and partitioned into approximately equal-frequency bins while keeping ties together; each bin is represented by its sample mean earnings. A requested 128 bins produces 113 distinct numerical support values because ties are not split. Raw earnings range from 0 to 155,760 dollars. This preprocessing step defines the empirical finite-grid outcome and is \emph{not} claimed to preserve the exact continuous-earnings ATE; the certified stochastic compression is applied only after this finite-support target has been defined.

Fixing the number of bins in advance does not fix those categories. The coverage proof allows adaptive compression of a fixed original grid, but it does not justify treating these fitted bins as fixed. For population inference one can specify the grid externally or learn and freeze a complete binning rule on independent data before using the inference sample.

For each instrument arm, the nominal 95\% simultaneous Clopper--Pearson/Bonferroni cell box is constructed on the 113-point outcome-by-treatment table. The original and compressed robust LPs use the same confidence construction and certification tolerance. Table~\ref{tab:jtpa-app} reports the resulting intervals and bound-computation timings.

\begin{table}[htbp]
\centering\small
\caption{JTPA finite-support robust intervals. Inflation is relative to the original robust interval; speedup uses measured bound-computation wall time.}
\label{tab:jtpa-app}
\begin{tabular}{lrrrr}
\toprule
method & interval (USD) & width & inflation & speedup\\
\midrule
original & $[-42{,}726,58{,}042]$ & 100,768 & -- & $1.0\times$\\
$M=8$ & $[-43{,}116,58{,}085]$ & 101,201 & 0.430\% & $107.9\times$\\
$M=16$ & $[-42{,}957,58{,}085]$ & 101,042 & 0.272\% & $78.1\times$\\
$M=32$ & $[-42{,}855,58{,}055]$ & 100,909 & 0.140\% & $33.8\times$\\
$M=64$ & $[-42{,}819,58{,}046]$ & 100,865 & 0.096\% & $12.4\times$\\
\bottomrule
\end{tabular}
\end{table}
The original method wall time is 0.949 s; compressed wall times are 0.0088, 0.0122, 0.0281, and 0.0766 s for $M=8,16,32,64$. All compressed robust intervals contain the original robust interval. The largest JTPA LP certificate diagnostic is below $1.2\times10^{-10}$, comfortably inside the $2\times10^{-8}$ acceptance threshold.

\section{Detailed related-work positioning}\label{app:rw}
Table~\ref{tab:rw-app} summarizes the closest conceptual lineages and the claim boundary.
\begin{table}[htbp]
	\centering\scriptsize
	\caption{Closest conceptual lineages and the claim boundary.}
	\label{tab:rw-app}
\begin{tabular}{p{2.2cm}p{2.5cm}p{2.7cm}p{3.1cm}}
\toprule
Lineage & Representative work & Typical guarantee & Relation to this work\\
\midrule
Sharp IV bounds & Balke--Pearl \citep{balkepearl1997}; Boushehrian et al. \citep{boushehrian2026} & Exact/sharp bounds or exact representation limits & Motivates controlled relaxation; we do not claim to beat the lower bound for exact sharp formulas.\\
Discrete causal optimization & Duarte et al. \citep{duarte2024}; Sachs et al. \citep{sachs2023} & Optimization or symbolic bounds on a fixed representation & Our layer changes representation before the same class of causal optimization.\\
Partial-ID inference & Chernozhukov et al. \citep{chernozhukov2007}; Rosen \citep{rosen2008}; Song et al. \citep{song2024} & Confidence regions/sets under sampling uncertainty & We add a simple nonasymptotic outer box that remains valid after target-preserving compression.\\
Coarsening & Gabriel et al. \citep{gabriel2025}; Ou--Nabi \citep{ou2026} & Effects or bias induced by coarsening & We preserve the designated finite-support target exactly model-by-model.\\
Dual quantization & Pag\`es--Wilbertz \citep{pageswilbertz2012} & Mean-preserving stochastic splitting & Supplies the interpolation primitive; no causal identified-set certificate by itself.\\
Causal abstraction & Rubenstein et al. \citep{rubenstein2017}; Beckers--Halpern \citep{beckershalpern2019}; Geiger et al. \citep{geiger2025}; Xia--Bareinboim \citep{xia2025}; Buchholz et al. \citep{buchholz2024} & Cross-level causal-query or mechanism correspondence & Our guarantee is target-specific, one-sided, and permits extra surrogate latent models.\\
\bottomrule
\end{tabular}
\end{table}

\end{document}